\documentclass[aps,prl,reprint,superscriptaddress,amsmath,amssymb]{revtex4-2}
\usepackage{graphicx}
\usepackage{bm}
\usepackage{enumitem}
\usepackage{epsfig}
\usepackage{amsmath}
\usepackage{subcaption}
\usepackage{xcolor}
\usepackage[T1]{fontenc}
\usepackage{lmodern,microtype,booktabs,tabularx}

\newcommand{\dd}{\mathrm{d}}
\newcommand{\bea}{\begin{equation}\begin{aligned}}
\newcommand{\eea}{\end{aligned}\end{equation}}

\DeclareMathOperator{\Li}{Li}
\graphicspath{{./}{../sivers_prl/}}
\allowdisplaybreaks[1]

\begin{document}

\title{Quark Sivers Function and Qiu-Sterman Evolution at Two Loops}
\author{Long-Bin Chen}
 \email{chenlb@gzhu.edu.cn}
 \affiliation{School of Physics and Materials Science, Guangzhou University, Guangzhou 510006, China}
\author{Yao Ji}
 \email{yaoji@cuhk.edu.cn}
 \affiliation{School of Science and Engineering, The Chinese University of Hong Kong, Shenzhen, Guangdong 518172, China}
 \affiliation{South China Center for Particle and Nuclear Physics, Southern Center for Nuclear-Science Theory (SCNT), Institute of Modern Physics, Chinese Academy of Sciences, Huizhou 516000, China}
\author{Xiaohui Liu}
 \email{xiliu@bnu.edu.cn}
 \affiliation{School of Physics and Astronomy, Beijing Normal University, and Key Laboratory of Multiscale Spin Physics (Beijing Normal University), Ministry of Education, Beijing 100875, China}
 \affiliation{South China Center for Particle and Nuclear Physics, Southern Center for Nuclear-Science Theory (SCNT), Institute of Modern Physics, Chinese Academy of Sciences, Huizhou 516000, China}
\author{Alexey Vladimirov}
 \email{alexeyvl@ucm.es}
 \affiliation{Departamento de Física Teórica and IPARCOS, Universidad Complutense de Madrid, Plaza de Ciencias 1, 28040 Madrid, Spain}

\begin{abstract}
We present, for the first time, the two-loop matching coefficients for the quark Sivers function and the two-loop evolution kernel of the Qiu-Sterman function. Together with the known TMD evolution kernels, these results enable the N$^3$LL TMD resummation of the quark Sivers function. We find that the two-loop corrections reduce the magnitude of the Sivers function relative to the one-loop prediction in the valence peak region. The diagonal approximation closely reproduces the full matching, but it can substantially overestimate the scale derivative of the Qiu-Sterman function. We also find that the leading small-$x$ singularities of both the matching coefficients and the evolution kernels are expressed through universal, flavor-independent correlators associated with the Burkardt sum rule and the spin-dependent odderon.
\end{abstract}

\maketitle

\textbf{\emph{{\color{magenta}Introduction.}}}
The quark Sivers function describes a left-right asymmetry in the transverse momenta of unpolarized quarks in a transversely polarized proton~\cite{Sivers:1989cc}. Its sign reverses between semi-inclusive deep-inelastic scattering (SIDIS) and Drell-Yan production because the Wilson lines in the two processes point in opposite directions~\cite{Collins:2002kn}. Measurements in both processes~\cite{HERMES:2009lmz, COMPASS:2017jbv} constrain this transverse-momentum-dependent (TMD) distribution through global fits~\cite{Cammarota:2020qcw,Echevarria:2020hpy,Bury:2020vhj,Bury:2021sue,Gamberg:2022kdb}. Mapping the quark Sivers function by flavor, from the valence region into the sea, is a key goal of the future Electron-Ion Collider (EIC)~\cite{Boer:2011fh,Accardi:2012qut,AbdulKhalek:2021gbh,Anselmino:2011ay,Liu:2018trl,Liu:2020dct,Kang:2020fka,Lee:2022kdn,Liu:2022wop,Kang:2023big,Deng:2024bex,Fang:2025dee,Cao:2026fzq}.

At small transverse separations, $b_T \ll \Lambda_{\rm QCD}^{-1}$, the Sivers function $f_{1T,i}^{\perp}$ is matched onto collinear twist-$3$ matrix elements ${\boldsymbol \Phi}$ as~\cite{Boer:2003cm,Ji:2006ub,Scimemi:2019gge}
\bea\label{eq:em-general}
f_{1T,i}^{\perp}(x,b_T;\mu,\zeta)
 = {\sigma\pi} 
 \int[\dd y] \,{\boldsymbol C}_{i}(x,\boldsymbol y;b_T,\mu,\zeta) \cdot 
 {\boldsymbol \Phi}(\boldsymbol y;\mu)\,,
\eea 
where $i$ labels the quark flavor, $\mu$ and $\zeta$ are the renormalization and rapidity scales, and $\sigma$ is the process-dependent sign factor, $\sigma=+1$ ($-1$) for Drell-Yan (SIDIS). Positive (negative) values of $x$ correspond to the quark (antiquark) distribution.
The symbol $\boldsymbol y$ denotes a set of three arguments $(y_1,y_2,y_3)$, constrained by the measure $[\dd y] = \dd y_1 \dd y_2 \dd y_3\delta(y_1+y_2+y_3)$, with $|y_j|\leq1$. The symbol $\boldsymbol\Phi=(T_i,\Delta T_i,G_\pm,Y_\pm)$ denotes the matrix elements of twist-$3$ light-ray operators. Here, $T_i$ and $\Delta T_i$ correspond to the quark-gluon-quark operator $g_s \bar q_i(z_1 n)F_\beta{}^{+}(z_2 n)\Gamma^{\beta\alpha} q_i(z_3 n)$ with $\Gamma^{\beta\alpha} =\gamma^+ g^{\beta\alpha}$ and $\Gamma^{\beta\alpha} =\gamma^+\gamma_T^{\beta\alpha}$, respectively~
\footnote{Throughout the matching computation, we use $\gamma^+\gamma_T^{\beta\alpha}$ in $d$ dimensions with $\overline{\mathrm{MS}}$ subtraction, where $\gamma_T^{\beta\alpha}=[\gamma_T^\beta,\gamma_T^\alpha]/2$ \cite{Gutierrez-Reyes:2017glx,Braun:2021tzi}. This tensor is dual to $\gamma^+\gamma_5$ only in four dimensions. For flavor-nonsinglet combinations, the conversion to the anticommuting-$\gamma_5$ prescription of naive dimensional regularization requires a finite renormalization of the twist-$3$ operators \cite{Larin:1993tq}.}. 
The functions $G_\pm$ and $Y_\pm$ correspond to the different projections of the three-gluon matrix elements of the operators $g_s c_\pm^{abc}F_a^{\alpha+}(z_1 n)F_b^{\beta+}(z_2 n)F_c^{\gamma+}(z_3 n)$, with $c_+^{abc}=i f^{abc}$ and $c_-^{abc}=d^{abc}$ (the precise definitions are given in refs.~\cite{Braun:2009mi, Rodini:2024usc, Scimemi:2019gge}). The functions $\boldsymbol C_i$ are the matching coefficients, which can be computed perturbatively. At present, these coefficients are known at one loop for both the quark~\cite{Scimemi:2019gge, Rein:2022odl} and gluon~\cite{Alvaro:2026nip} Sivers functions.

A significant role in studies of transverse-spin asymmetries is played by the so-called Efremov-Teryaev-Qiu-Sterman (QS) function~\cite{Efremov:1981sh, Qiu:1991pp}. It is the quark twist-$3$ matrix element at zero gluon momentum fraction, $T_i(x;\mu)\equiv T_i(-x,0,x;\mu)$, and it gives the tree-level term of Eq.~(\ref{eq:em-general})~\cite{Boer:2003cm, Ji:2006ub, Kang:2011mr, Scimemi:2018mmi}. The QS function is not autonomous, since it mixes with the other twist-$3$ distributions through the evolution equation 
\bea \label{eq:ev-qiu-sterman}
 \frac{\dd T_i(x;\mu)}{\dd\ln\mu^2}
 &= \int[\dd y] \,{\boldsymbol P}_{i}(x,\boldsymbol y;\mu) 
 \cdot 
 {\boldsymbol \Phi}(\boldsymbol y;\mu)\,, 
\eea 
where $\boldsymbol P_i$ is the collinear evolution kernel. Its leading-order part $\boldsymbol P_i^{(0)}$ has been known for a long time~\cite{Kang:2008ey, Braun:2009mi, Braun:2009vc, Kang:2012em, Ji:2014eta}. Together with the one-loop matching, it has been used in global extractions of the Sivers and QS functions~\cite{Echevarria:2020hpy, Bury:2020vhj, Bury:2021sue}.

The most recent phenomenological studies~\cite{Vladimirov:2025qrh, Portela:2026wwn}, performed at one-loop accuracy, have shown that twist-$3$ effects and their evolution are essential for a unified description of global polarized data. Higher-loop corrections are expected to have a sizable impact, yet they remain entirely unexplored. In this Letter, we take the first step into this territory and analytically compute the two-loop matching coefficients for the Sivers function. The same computation delivers the two-loop evolution kernel for the QS function and reveals an intriguing universal behavior at small $x$, which may point to elements of QCD that are not yet fully understood.

\textbf{\emph{{\color{magenta}Method.}}}
We perform the small-$b_T$ operator product expansion of the quark TMD operator that generates $f_{1T}^\perp$
\bea 
{\cal O}_{\rm DY}(X,Y) \equiv 
{\bar q}(X) 
\gamma^+  W_{\rm DY}[X,Y] 
q(Y) \,, 
\eea 
with $X \equiv z_1 n + \frac{b_T}{2}$ 
and $Y\equiv z_2 n - \frac{b_T}{2}$, 
using the background-field method~\cite{Scimemi:2019gge, Vladimirov:2021hdn}. We employ the background-field Feynman gauge for quantum fields and the light-cone gauge for background fields. 
We work in $d=4-2\epsilon$ dimensions and regulate rapidity divergences using the modified $\delta$ regulator, 
\bea 
[X,X_{-\infty} ] &
=P\exp\left[
ig_s\int_{-\infty}^{0}\dd s\,
n\cdot A(X+sn)
\right] \\ 
&\to 
 P\exp\left[
ig_s\int_{-\infty}^{0}\dd s\,
 e^{\delta s} \,
n\cdot A(X+sn)
\right]\,, 
\eea 
which exponentially damps each gluon insertion along the Wilson lines~\cite{Echevarria:2015byo,Echevarria:2016scs}. We default to the Drell-Yan Wilson line,  $W_{\rm DY}=[X,X_{-\infty}]
[X_{-\infty},Y_{-\infty}]
[Y_{-\infty},Y]$, in this calculation. 

\begin{figure}[!htbp]
  \centering
  \includegraphics[width=\columnwidth]{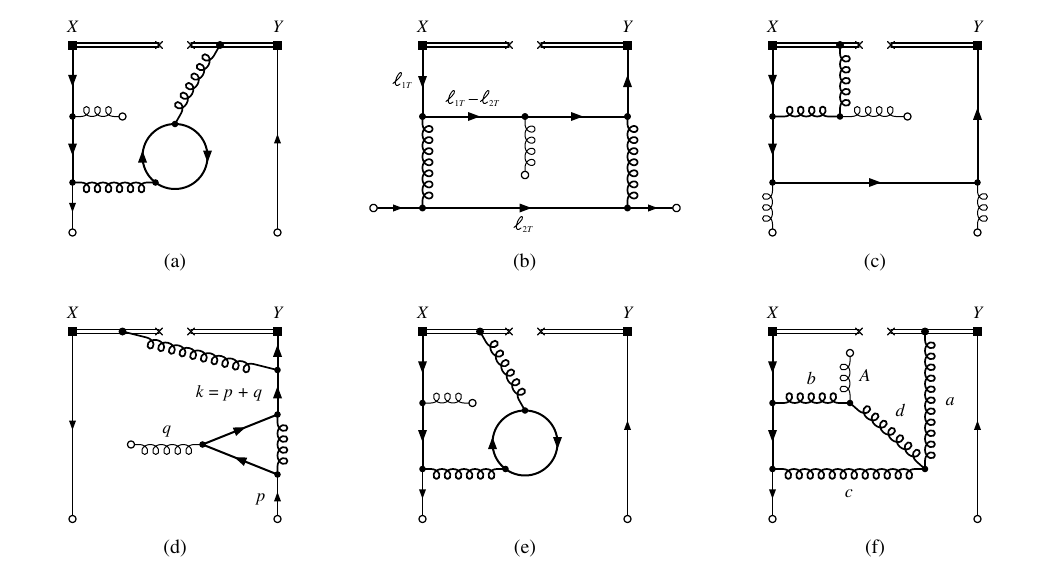}
  \caption{Representative NNLO diagrams for the computation of the quark Sivers function at small-$b_T$. The black squares denote the insertion of the TMD operator, double lines represent Wilson lines, and open circles indicate external background fields. Panels (a)–(c) illustrate the quark nonsinglet, pure-singlet, and gluon channels, respectively. (b) also exemplifies a coupled two-loop integral. 
  In (d), the quark propagator carrying $k=p+q$ is forced on shell if $p\| q$.
  In (e), the gluon attaches to the Wilson line on the same side of the operator, leaving the loop integral without a transverse scale. Diagram (f) vanishes identically, since $f^{Abd}f^{acd}t^ct^bt^a\propto f^{Abd}\delta^{bd}=0$. }
  \label{fig:diagrams}
\end{figure}

The computation is performed in the following order. The two-loop diagrams are generated by automated Wick contractions, including the ordered gluon emissions from both Wilson lines, and independently cross-checked against {\tt QGRAF}~\cite{Nogueira:1991ex}. We obtain $4364$ distinct original topologies. They naturally split into quark nonsinglet, quark pure-singlet, and three-gluon channels, illustrated in Figs.~\ref{fig:diagrams}(a)–(c), respectively.  Discarding diagrams with vanishing color or Lorentz structures and scaleless integrals in dimensional regularization, we arrive at $425$ candidate diagrams for the calculation. Figures~\ref{fig:diagrams}(e) and (f) illustrate examples of a scaleless integral and a vanishing color factor, respectively.

Next, for each topology, we assign independent loop momenta $\ell =(\ell_1,\ell_2)$ and construct its expressions with explicit propagators, eikonal denominators, and transverse Fourier phases, 
$\mathcal I_G(y,b_T;\epsilon,\delta)=
\int_{\ell}
e^{i
[{\boldsymbol \ell}_T]\cdot\boldsymbol b_T}
\mathcal A_G(y,\ell;\epsilon,\delta)$.  
The computation of the Sivers function requires only the terms linear in $b_T$. So the background fields are expanded in $b_T$ up to twist-$3$ accuracy~\cite{Scimemi:2019gge}, and combined with the remaining background field insertions using the equations of motion and background-field Ward identities~\cite{Eguchi:2006mc, Aguilar:2016vin, Mukherjee:2025aiw}. The result is projected onto the twist-$3$ quark-gluon-quark and three-gluon correlators~\cite{Braun:2009mi,Scimemi:2019gge}.

We evaluate the remaining dimensionless scalar integrals directly in transverse coordinate space, keeping the full Fourier phases unexpanded. The vacuum-polarization insertions, as in Fig.~\ref{fig:diagrams}(a), are first integrated out analytically, yielding gluon propagators raised to non-integer powers~\cite{Echevarria:2015byo,Scimemi:2016ffw}. For coupled two-loop integrals, as in Fig.~\ref{fig:diagrams}(b), we introduce Schwinger parameters and perform the loop-momentum integrations analytically using Gaussian generating functions~\cite{Tarasov:1996br,Tarasov:1997kx,Anastasiou:1999bn,Bogner:2010kv}. The overall Schwinger scale is integrated out analytically, and the remaining parameter integrals are evaluated through changes of variables, endpoint subtractions, and analytic integration~\cite{Binoth:2000ps,Binoth:2003ak,Heinrich:2008si}. For selected three-gluon contributions, we instead first perform the light-cone minus integrations by residues at fixed plus momenta, followed by the transverse-momentum integration~\cite{Diehl:2019rdh,Diehl:2021wpp}. The longitudinal-momentum constraints are then imposed to obtain the bare kernels, keeping their full pole structure, rapidity logarithms, and finite terms.

The collinear counterterms are obtained by evaluating the two-loop matrix elements of the twist-$3$ light-ray operators with off-shell external partons to regulate infrared divergences, in general covariant gauges. For local UV counterterms, we Taylor-expand the integrands in the external momenta, keeping only terms that can contribute to UV poles, and apply infrared rearrangement techniques with an auxiliary mass to avoid spurious infrared divergences~\cite{Chetyrkin:2018dce, Herzog:2017jgk}. We subtract the ultraviolet divergences of the one-loop subdiagrams and extract the remaining ultraviolet poles~\cite{Herzog:2017jgk}, including contributions from quark-gluon-quark and three-gluon operator mixing~\cite{Braun:2009mi}. We then evaluate the renormalized operators at the soft-gluon-pole (SGP) configuration~\cite{Eguchi:2006mc, Braun:2009mi}, $x_g=0$, relevant to the Sivers function. As a check, we find that the one-loop UV poles reproduce the corresponding Qiu-Sterman evolution kernel~\cite{Braun:2009mi}. At two loops, the double poles agree with the renormalization-group prediction obtained from the one-loop evolution kernels.

Finally, we combine the bare contributions with the soft-factor subtraction, the coupling and TMD ultraviolet renormalizations, and the counterterms of the collinear twist-$3$ operators~\cite{Echevarria:2016scs, Braun:2009mi, Scimemi:2019gge}. The finite matching coefficients are extracted in the $\overline{\mathrm{MS}}$ scheme. The cancellation of the residual poles against the independently computed twist-$3$ operator counterterms provides a nontrivial consistency check of our calculation. Further checks are the exact reproduction of the one-loop expression~\cite{Scimemi:2019gge, Rein:2022odl}; the agreement of the NNLL logarithms with the known RGE predictions, including the contribution of the two-loop Collins–Soper kernel~\cite{Becher:2010tm, Echevarria:2015byo}; the reproduction of the leading threshold logarithm of the Sivers matching~\cite{delRio:2025qgz} and of the nonsinglet small-$x$ double logarithm predicted by evolution~\cite{Zhou:2026uzo}; and the cancellation of the dependence on the covariant gauge parameter $\xi$. Altogether, these checks provide strong support for our results.

\textbf{\emph{{\color{magenta}Results and Discussion.}}} 

\emph{Full NNLO results} ---
Expanding the matching coefficients in Eq.~\eqref{eq:em-general} in $a_s \equiv \alpha_s/(4\pi)$ gives 
\bea\label{eq:fo-matching} 
 {\boldsymbol C}_{i}&={\boldsymbol C}_{i}^{(0)}+a_s {\boldsymbol C}_{i}^{(1)}+a_s^2 {\boldsymbol C}_{i}^{(2)}+\mathcal O(a_s^3).
\eea 
The NLO matching coefficients ${\boldsymbol C}_{i}^{(1)}$ have been calculated in refs.~\cite{Scimemi:2019gge,Rein:2022odl} and are reproduced here. The result of this Letter is the complete analytic expression for ${\boldsymbol C}_{i}^{(2)}$ (and, as a by-product, the two-loop part of ${\boldsymbol P}_{i}$ defined in Eq.~\eqref{eq:ev-qiu-sterman}). The explicit expressions are too lengthy to fit in a Letter and are presented in the Supplemental~Material (SM). 

\begin{figure}[t]
  \centering
  \includegraphics[width=\columnwidth]{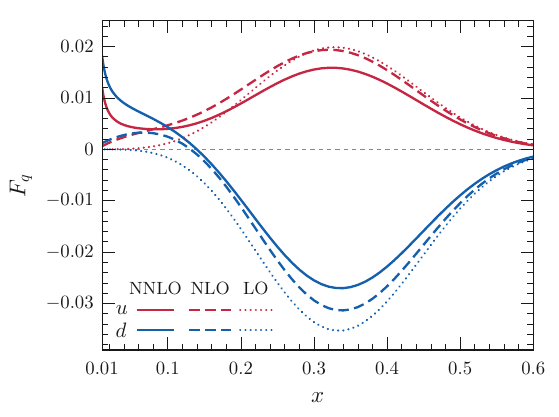}
  \caption{Comparison of the Sivers function $F_q=f_{1T,q}^{\perp}/(\sigma\pi)$ computed at $\mu=\sqrt{\zeta}=1\,\mathrm{GeV}$ and $b_T=2e^{-\gamma_E}\,\mathrm{GeV}^{-1}$ at different perturbative orders using collinear input from ref.~\cite{Portela:2026wwn}. Solid, dashed and dotted curves show the NNLO, NLO and LO results, respectively, for $u$ (red) and $d$ (blue) quarks.  }
  \label{fig-sivers-nnlo-vs-nlo}
\end{figure}

For illustrative purposes, we demonstrate the effect of the NNLO matching coefficients on the $u$- and $d$-quark Sivers functions $F_q$ in fig.~\ref{fig-sivers-nnlo-vs-nlo}, compared with their NLO results. We shall leave the comprehensive phenomenological analysis to future work.
For the proton twist-$3$ matrix elements $T_q$ and $\Delta T_q$ with $q=u,d,s$ and the three-gluon functions, we use the mean parameter values of the main fit in ref.~\cite{Portela:2026wwn}. At both orders, we set $n_f=3$, $\mu=\sqrt{\zeta}=\mu_b=2e^{-\gamma_E}/b_T=1\,\mathrm{GeV}$ and $\alpha_s(\mu_b)=0.47$, and use the full matching coefficients, convolved with all twist-$3$ correlators. In the peak region, the two-loop correction reduces $|F_q|$ by about $15\%$ relative to NLO. At small $x$, the correction is positive for both flavors and grows rapidly as $x$ decreases. These corrections could shift the twist-$3$ matrix elements extracted at NLO once an NNLO matching is taken into account.

\emph{Diagonal approximation} ---
Earlier Sivers analyses often use the diagonal approximation in both the matching coefficient and the QS function evolution kernel ~\cite{Echevarria:2014xaa,Wang:2018pmx,Echevarria:2020hpy,Bury:2021sue}. Off-diagonal matching first enters at two loops at $\mu=\sqrt{\zeta}=\mu_b$, and our results therefore allow a test of this approximation. 
\begin{figure}[b]
  \centering
  \includegraphics[width=\columnwidth]{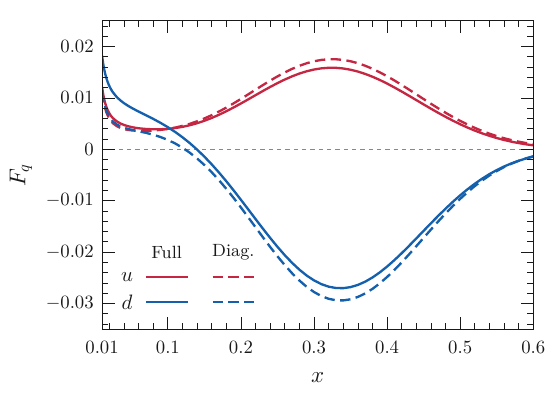}
  \caption{Comparison of the diagonal approximation with the full result for the quark Sivers function.}
  \label{fig-sivers-diag-vs-full}
\end{figure}

With the same settings as above, Fig.~\ref{fig-sivers-diag-vs-full} compares full and diagonal NNLO matching. The diagonal curve in Fig.~\ref{fig-sivers-diag-vs-full} includes the full NLO result and the two-loop soft-gluon-pole terms. We also count the leading small-$x$ term from the two-dimensional kernels as diagonal because it depends only on diagonal quark-singlet and three-gluon moments (see below). Overall, this approximation reproduces well the full fixed-order matching. 

In the diagonal approximation, the evolution of the QS function in Eq.~\eqref{eq:ev-qiu-sterman} reduces to 
\bea \label{eq:ev-qiu-sterman-diag}
 \frac{\dd T_i(x;\mu)}{\dd\ln\mu^2}
\simeq 
\int_{|x|}^1 \frac{\dd z}{z}
\left[a_s P_{\mathrm{diag}}^{(0)}(z) + a_s^2 P_{\mathrm{diag}}^{(1)}(z)\right] T_i\!\left(\frac{x}{z};\mu\right) \,.
\eea 
The LO evolution kernel is known as~\cite{Braun:2009mi,Echevarria:2020hpy}
\bea 
P_{\mathrm{diag}}^{(0)}
= P_{qq}^{(0)} + C_A p_{qq}(z) 
= 2 {\cal P}_{qq}^{(0)} - 2C_A\delta(1-z) \,,
\eea
where $P_{qq}^{(0)}$ can be found in Eq.~\eqref{ev-p-lo} of the SM. Here, $p_{qq}(z) = (1+z^2)/(1-z)_+ $ and ${\cal P}_{qq}^{(0)} = C_F (\frac{1+z^2}{1-z})_+$ is the LO twist-$2$ quark splitting function. 
The full two-loop calculation gives the new ${\cal O}(a_s^2)$ kernel 
\bea \label{eq:diag-kernel-nnlo}
P_{\mathrm{diag}}^{(1)}
 &= P_{qq}^{(1)}
 + \left[C_A^2\left(\frac{58}{9}-2\zeta_2\right)
 - \frac{10}{9}C_A n_f\right]p_{qq}(z)    \\
 &\quad - C_A^2(1+z^2)
 \left[\frac{\ln(1-z)}{1-z}\right]_{+} \,, 
\eea 
with $ P_{qq}^{(1)}$ given in Eq.~\eqref{ev-p-pqsplit} of the SM.
\begin{figure}[!htbp]
  \centering
  \includegraphics[width=\columnwidth]{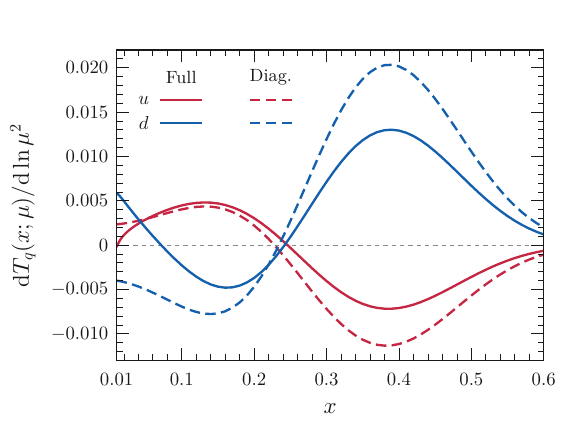}
  \caption{Scale derivative $\dd T_q(x;\mu)/\dd\ln\mu^2$ of the $u$- and $d$-quark QS functions through two loops, evaluated with the full evolution kernel and in the diagonal approximation.}
  \label{fig-sivers-evolution-full-vs-diag}
\end{figure}

Fig.~\ref{fig-sivers-evolution-full-vs-diag} compares the $u$- and $d$-quark Qiu-Sterman scale derivatives through two loops using the full kernel and its diagonal approximation in Eq.~\eqref{eq:ev-qiu-sterman-diag}. Unlike the matching case, near their extrema at $x \simeq 0.4$, the diagonal approximation overestimates the magnitudes of both differential evolutions by more than $50\%$, suggesting that care is needed when applying the diagonal approximation.

\emph{Small-$x$ limit} ---  For $|x|\ll 1$, the matching formula  takes the remarkably compact form (here at $\mu=\sqrt{\zeta} = \mu_b$)
\bea \label{eq:smallx-matching}
F_i(x) &\simeq  T_i(x)
       +\frac{a_s g_0}{4x}-\frac{a_s^2 C_A M_+}{9|x|}
       \\ & + \frac{a_s^2C_A}{x} \left(\frac{80}{27}-\frac43\zeta_2\right) M_-
         \\
 &\quad+\frac{a_s^2 }{x}\left[
       \left(\frac{80}{27}-\frac43\zeta_2\right) C_A    \ln\frac{1}{|x|}  +h_f \right] g_0 \,,
\eea 
where $F_i=f_{1T}^\perp/\sigma \pi$, and 
\bea
h_f={}&C_A\left(-\frac{18521}{1296}+\frac{85}{18}\zeta_2+\frac56\zeta_3\right)\\&+C_F\left(-\frac{15}{8}-\frac14\zeta_2+\frac{16}{3}\zeta_3\right)\,.
\eea 
The constants $g_0$, $M_\pm$ are defined as
\begin{eqnarray}
g_0 &=& G_-(0) \,,\notag \\ 
M_+ &=& 
\int_0^1 \dd w  \left[ T_\Sigma(w)+T_\Sigma(-w) 
+ 
\frac{G_+(w)+Y_+(w)}{w}  \right] \,,
\notag\\
\label{def:M-}
M_- &=&
\int_0^1 \dd w \bigg[
\frac{N_c^2-4}{N_c^2}
\left(T_\Sigma(w)-T_\Sigma(-w)\right) 
 \\\notag
&&  \hspace{8.ex}\nonumber
+
\frac{G_-(w)+Y_-(w)-g_0}{w}
\bigg]\,,
\end{eqnarray} 
where $G_\pm(x)=G_\pm(-x,0,x)$, $Y_\pm(x)=Y_\pm(-x,0,x)$ and $T_\Sigma(x)=\sum_{f}T_f(x)$. Note that $G_+(0)=Y_\pm(0)=0$ due to the permutation symmetries; thus, integrals are regular at $w=0$. The small-$x$ limit of the evolution for the QS function is also expressed via the same constants
\bea 
\frac{\dd T_i(x;\mu)}{\dd \ln \mu^2}
\simeq &\frac{a_sg_0}{3x}
+ \frac{4a_s^2C_A}{3|x|}M_+
+ \frac{8 a_s^2C_A}{9x} M_-
 \\ 
& + \frac{a_s^2}{x}
\left( \frac{8}{9}C_A \ln\frac{1}{|x|}+h_p \right) g_0 \,, 
\eea 
with
\bea 
h_p = C_A\left(-\frac{37}{12}
+\frac{1}{3}\zeta_2 \right) + \frac{3}{2}C_F \,. 
\eea 

In the light-cone gauge, the constant $M_+$ reflects the correlation between the total light-cone color-charge density and the transverse gauge field at light-cone infinity~\cite{Burkardt:2004ur},
$\epsilon_T^{ij}S_T^{j} M_+
\propto
\langle P,S_T|
J^{+a}(0)
\left[
A_a^{i}(+\infty)-A_a^{i}(-\infty)
\right]
|P,S_T\rangle$,
where $J^{+a}$ includes both the quark and gluon contributions to the color-charge density. 
At leading order in the matching, $\epsilon_T^{ij}S_T^{j} M_+$  is proportional to the net transverse-momentum shift of all partons in a transversely polarized proton~\cite{Burkardt:2004ur, delRio:2024vvq}, 
$\langle {k}^i_{\rm tot} \rangle \propto  \sum_{f=q,\bar q, g}
\epsilon_T^{ij}S_T^{j}  
\int_{0}^1 dx \int_0^\mu d^2{\boldsymbol k}\, \frac{{\boldsymbol k}^2}{2M} f_{1T}^\perp(x,{\boldsymbol k};\mu,\mu^2)$. 
Interestingly, the small-$x$ behavior in Eq.~(\ref{eq:smallx-matching}) provides a complementary perspective on the Burkardt sum rule. The contributions proportional to $g_0$ and $M_-$ are odd in $x$ and thus vanish upon symmetric integration. In contrast, the $C$-even contribution proportional to $M_+/|x|$ generates a logarithmic divergence in the $x$-integral of the quark Sivers matching contribution, unless $M_+ = 0$, as required by the Burkardt sum rule~\cite{Burkardt:2004ur}.

The role of $M_+$ appears to extend beyond the Sivers function. By examining the results available in the literature, we find that the same twist-$3$ combination can be identified in the leading small-$x$ behavior of a rather diverse class of distributions and evolution kernels~\cite{Boer:2015pni, Boer:2016fqd, Hatta:2012jm, Koike:2019zxc, Braun:2009mi, Schafer:2013opa, Rodini:2024usc, Chen:2024bpj, Portela:2026wwn}. Consequently, if the Burkardt sum rule holds, the associated small-$x$ singularities in this sector, including that in Eq.~(\ref{eq:smallx-matching}), vanish. The recurring appearance of this combination, along with its connection to the Burkardt sum rule~\cite{Burkardt:2004ur, Zhou:2015lxa, Portela:2026wwn}, suggests that the condition $M_+=0$ has a fundamental field-theoretical origin, which is not yet known.

The $C$-odd $1/x$ contribution proportional to $M_-$ and $g_0$ also exhibits an intriguing structure. The constant $g_0$ probes the $C$-odd three-gluon correlation at vanishing longitudinal momentum fraction and is closely related to the spin-dependent odderon~\cite{Zhou:2013gsa, Boer:2015pni, Boer:2016xqr, Dong:2018wsp, Boussarie:2019vmk, Benic:2024fbf, Benic:2026idy, Benic:2026nnf}. The same $g_0$ also arises in the leading small-$x$ behavior of various twist-$3$ matching and evolution kernels~\cite{Kang:2008ey, Braun:2009mi, Ma:2012xn, Dai:2014ala, Scimemi:2019gge, Rein:2022odl, Rodini:2024usc}, as well as in the Sivers-type nucleon energy correlator~\cite{Chen:2024bpj, Mantysaari:2025mht}. The constant $M_-$ combines the three-gluon correlation with the difference between the quark and antiquark contributions, and also appears in the small-$x$ limit of the perturbative tails of all three $T$-odd dipole-type gluon TMDs~\cite{Boer:2015pni}, as well as in the one-loop evolution of the $C$-odd three-gluon correlation~\cite{Braun:2009mi, Schafer:2013opa, Rodini:2024usc}.

The leading small-$x$ singularity in Eq.~\eqref{eq:smallx-matching} is flavor independent, which explains why $F_u$ and $F_d$ share the same sign in Fig.~\ref{fig-sivers-nnlo-vs-nlo} at small $x$, in contrast to their familiar opposite signs in the valence region. The parametrization at the input scale $\mu_b=1\,\mathrm{GeV}$ gives $g_0=0$, yet the $C$-odd $M_-$ term still induces the rise in Fig.~\ref{fig-sivers-nnlo-vs-nlo} at small $x$. About $95\%$ of $M_-$ comes from the integration region $w>0.1$ in Eq.~\eqref{def:M-}, illustrating how matching transfers spin correlations from larger momentum fractions to small $x$. 

\textbf{\emph{{\color{magenta}Conclusion.}}}
In this Letter, we presented the expression for the two-loop matching coefficients for the quark Sivers function and determined the two-loop Qiu-Sterman evolution kernel. This is the first complete computation of twist-three observables at two loops in QCD. Our results reproduce the known one-loop expressions, the large-$x$ asymptotics, and the anomalous dimensions. Together with the known TMD evolution kernels~\cite{vonManteuffel:2020vjv, Moch:2005id, Becher:2006mr, Li:2016ctv, Vladimirov:2016dll}, these results enable N$^3$LL TMD resummation of the quark Sivers function and set a precision benchmark for extracting transverse-spin correlations at current facilities and the future EIC~\cite{AbdulKhalek:2021gbh}. 

Using these results, we quantify the higher-order corrections to the Sivers and Qiu-Sterman functions. With inputs from the available global fit, the two-loop matching coefficients substantially shift the peak magnitude of the Sivers function and change the small-$x$ shape. At the canonical scales, off-diagonal correlations first enter the Sivers matching at two loops, allowing us to test directly the diagonal approximation used in earlier Sivers studies. We find that the diagonal approximation, supplemented by the leading small-$x$ term, reproduces the full matching coefficients well for the input used. However, in the evolution, the diagonal kernel overestimates the Qiu-Sterman evolution by more than $50\%$. This discrepancy favors using the full two-loop evolution kernel when combining data across scales.

At small $x$, the two-loop matching becomes flavor independent and depends only on three proton correlators. The $C$-even $1/|x|$ term is proportional to $M_+$, the twist-$3$ combination entering the Burkardt sum rule and related to the net transverse-momentum shift of all partons.  
Two other correlators govern the $C$-odd $\ln^n|x|/x$ terms, where $M_-$ combines the quark–antiquark difference with the three-gluon moment, and $g_0$ is the three-gluon correlation related to the spin-dependent odderon in the eikonal limit. The flavor independence of these terms implies the same sign for the $u$- and $d$-quark Sivers functions at small $x$, despite their opposite signs in the valence region. The $C$-odd $M_-/x$ term increases their value even for $g_0=0$ at the input scale. This illustrates how perturbative matching transfers spin correlations from larger momentum fractions to small $x$.

We notice that the same three correlators also appear in the leading small-$x$ terms of many other twist-$3$ distributions for transversely polarized hadrons. Often, the leading $C$-even pole, in flavor-singlet and chiral-even channels, is proportional to $M_+$ and therefore vanishes if the Burkardt sum rule $M_+=0$ is imposed. Studies of other observables and higher-order perturbative calculations can establish how general this pattern is. Understanding the dynamical conditions for the recurrence of these combinations and the origin of the Burkardt sum rule would clarify transverse-spin effects in QCD at small $x$.

In contrast to the twist-$2$ sector, where many studies exist on the interplay between collinear and high-energy factorization~\cite{Catani:1994sq, Ciafaloni:2005cg, Ciafaloni:2006yk, Kirschner:2009qu, Marzani:2015oyb, Bonvini:2026cxp}, the all-order structure of the twist-$3$ sector remains largely unexplored. In light of the universal structure observed here, it would be particularly interesting to investigate whether the recently proposed framework of DGLAP/BFKL light-ray operator mixing~\cite{Chang:2025zib, Chen:2026rgc} can be extended to twist-$3$, and how the $C$-odd singularities are related to the high-energy evolution of the odderon~\cite{Bartels:1999yt, Kovchegov:2003dm}, given its connection to transverse-spin phenomena at small $x$~\cite{Zhou:2013gsa, Boer:2015pni, Dong:2018wsp}.

\begin{acknowledgments}
\textbf{\emph{{\color{magenta}Acknowledgments.}}}
We thank Jian Zhou for helpful discussions. 
L.~B.~C. is supported by the National Natural Science Foundation of China under Grant No.~12622504 and by the Guangdong Basic and Applied Basic Research Foundation under Grant No.~2025B1515020009.
Y.~J. is supported by the National Natural Science Foundation of China under Grant Nos.~12535006 and 12647103, by the Guangdong Basic and Applied Basic Research Foundation under Grant No.~2026A1515011306, and by the University Development Fund of the Chinese University of Hong Kong, Shenzhen, under Grant No.~UDF01003869.
X.~L. is supported by the National Natural Science Foundation of China under Grant Nos.~12625505 and 12547109, and by the Fundamental Research Funds for the Central Universities, Beijing Normal University.
A.~V. is supported by the Atracción de Talento Investigador program of the Comunidad de Madrid (Spain) under Grant No.~2020-T1/TIC-20204.
We acknowledge the use of {\tt ChatGPT}, under our direction, for code development and implementation and for writing assistance. We take responsibility for all results. 
X.~L. would like to thank the Erwin Schr{\"o}dinger International Institute for Mathematics and Physics at the University of Vienna for partial support during the Programme ``New Paradigms for Harnessing Quantum Field Theory at Colliders'', July 27--August 28, 2026.
\end{acknowledgments}

\nocite{Gutierrez-Reyes:2017glx,Braun:2021tzi,Larin:1993tq}
\bibliography{main}

\clearpage
\begin{widetext}
\begin{center}
  \large\bfseries Supplemental Material
\end{center}
\setcounter{equation}{0}
\renewcommand{\theequation}{S-\arabic{equation}}
\section*{I. Matching coefficients}

At leading power in the transverse separation $b_T$, the quark Sivers function matches onto collinear twist-$3$ matrix elements $\Phi_A$,
\begin{equation}\label{em-general}
\begin{aligned}
 F_i(x,b_T;\mu,\zeta)
 &\equiv \frac{f_{1T,i}^{\perp}(x,b_T;\mu,\zeta)}{\sigma\pi}
 =\sum_A\int[\dd y] \,C_{iA}(x,\boldsymbol y;b_T,\mu,\zeta)\,\Phi_A(\boldsymbol y;\mu),\\
 C_{iA}&=C_{iA}^{(0)}+a_s C_{iA}^{(1)}+a_s^2 C_{iA}^{(2)}+\mathcal O(a_s^3).
\end{aligned}
\end{equation}
Here $i$ is the observed quark flavor, $\sigma=+1$ for Drell-Yan and $\sigma=-1$ for semi-inclusive deep-inelastic scattering. The measure is $[\dd y]=\dd y_1\,\dd y_2\,\dd y_3\,\delta(y_1+y_2+y_3)$ with $|y_j|\leq1$. We write $\boldsymbol y=(-u-w,u,w)$.
The sum runs over the vector and axial-vector quark-gluon-quark distributions $T_m$ and $\Delta T_m$ for $n_f$ active flavors and the three-gluon distributions $G_\eta$ and $Y_\eta$. The color tensors for $\eta=+1$ and $-1$ are $\mathrm{i}f^{abc}$ and $d^{abc}$, respectively. Only $\eta=+1$ occurs for $N_c=2$.

We give the finite coefficients in the $\overline{\mathrm{MS}}$ scheme at the natural renormalization and rapidity scales,
\begin{equation}\label{em-scales}
 \mu=\mu_b=\frac{2e^{-\gamma_E}}{b_T},\qquad \zeta=\mu_b^2,\qquad a_s=\frac{\alpha_s(\mu_b)}{4\pi}.
\end{equation}
All matrix elements in the matching formula are evaluated at $\mu_b$. We use $C_A=N_c$, $C_F=(N_c^2-1)/(2N_c)$ and $\operatorname{tr}(t^a t^b)=\delta^{ab}/2$ for $SU(N_c)$. Here, $\Li_n$ denotes the classical polylogarithm of order $n$, $\zeta_n=\zeta(n)$, and $\gamma_E$ is the Euler constant.

At these scales, the tree term $T_i(-x,0,x)$ and the one-loop term both lie on $u=0$ in ${\bm y}$. At two loops,  there are also contributions on the two off-diagonal lines and over two-dimensional regions. Through this order, the matching is
\begin{equation}\label{em-sum}
 F_i(x,b_T;\mu_b,\mu_b^2)=F_i^{\rm pole}(x)+F_i^{\rm line}(x)+F_i^{\rm 2D}(x)+\mathcal O(a_s^3).
\end{equation}
We restrict our results to $0<|x|<1$.

\subsection*{Soft-gluon pole}

The soft-gluon pole is the part of the kernel proportional to $\delta(u)$ so that the gluon has vanishing momentum fraction. For a signed fraction $s$, we define the diagonal inputs by
\begin{equation}\label{em-diagonal-inputs}
 T_m(s)=T_m(-s,0,s),\quad T_\Sigma(s)=\sum_{m=1}^{n_f}T_m(s),\quad
 G_\eta(s)=G_\eta(-s,0,s),\quad Y_\eta(s)=Y_{\eta}(-s,0,s).
\end{equation}
For $0<x<1$ let $z=x/w$. With all coefficients evaluated at $z$, the pole contribution is
\begin{equation}\label{em-p-match}
\begin{aligned}
F_i^{\rm pole}(x)={}&\int_x^1\frac{\dd w}{w}\Big\{
 [\delta(1-z)+a_s C_{qq}^{(1)}+a_s^2 C_{qq}^{(2)}]T_i(w)
 +a_s^2 C_{q\bar q}^{(2)}T_i(-w)\\
&\qquad +a_s^2[C_{qq}^{S,(2)}T_\Sigma(w)+C_{q\bar q}^{S,(2)}T_\Sigma(-w)]\Big\}\\
&+\sum_{\eta=\pm1}\int_x^1\frac{\dd w}{w^2}\Big\{
 [a_s C_{qG}^{(1)}+a_s^2 C_{qG}^{(2)}]G_\eta(w)
 +a_s^2 C_{qY}^{(2)}Y_\eta(w)\Big\}.
\end{aligned}
\end{equation}
For $x<0$ the lower limit is $|x|$ and $z=|x|/w$. Exchange $w$ and $-w$ in the quark inputs and multiply each gluon term by $\eta=\pm 1$. The one-loop coefficients are
\begin{equation}\label{em-p-one}
 C_{qq}^{(1)}=(2C_F-C_A)(1-z)-C_F\zeta_2\delta(1-z),\qquad
 C_{qG}^{(1)}=\tfrac32 z(1-z),\qquad C_{qY}^{(1)}=0.
\end{equation}

\paragraph*{Quark coefficients.} 
For the input twist-$3$ quark forward matrix element $T_i(w)$, the two-loop coefficient is
\begin{equation}\label{em-p-cqsplit}
 C_{qq}^{(2)}(z)=C_A^2 C_{AA}(z)+C_F C_A C_{FA}(z)+C_F^2 C_{FF}(z)
 +C_A n_f C_{Af}(z)+C_F n_f C_{Ff}(z).
\end{equation}
\begin{equation}\label{em-p-caa}
\begin{aligned}
C_{AA}(z)={}&\frac{1+z^2}{(1-z)_+}\bigg[\frac{85}{27}+\zeta_3-8\Li_3(z)+2\Li_3(1-z)-4\ln(1-z)\ln^2z\\
&\qquad -2\ln(1-z)\Li_2(1-z)+4\ln z\big(\zeta_2-\Li_2(1-z)\big)\bigg]\\
&+\frac{26z}{3(1-z)_+}+(1-z)\left[\zeta_2+2\Li_2(1-z)-\frac{11}{2}\right]-z\ln(1-z)\\
&+\frac{49-90z+193z^2}{18(1-z)}\ln z+\frac{11+6z+5z^2}{12(1-z)}\ln^2z+\frac{1+z}{12}\ln^3z\\
&+\left(\frac{416}{27}-\frac73\zeta_2-10\zeta_3-\frac32\zeta_4\right)\delta(1-z).
\end{aligned}
\end{equation}
\begin{equation}\label{em-p-cfa}
\begin{aligned}
C_{FA}(z)={}&\frac{1+z^2}{(1-z)_+}\bigg[-\frac{170}{27}-12\zeta_3+26\Li_3(z)-6\Li_3(1-z)+13\ln(1-z)\ln^2z\\
&\qquad+6\ln(1-z)\Li_2(1-z)-14\ln z\big(\zeta_2-\Li_2(1-z)\big)-\ln^2(1-z)\ln z\bigg]\\
&-\frac{52z}{3(1-z)_+}+(1-z)\left[22-\zeta_2-8\Li_2(1-z)+2\ln(1-z)\ln z\right]+3z\ln(1-z)\\
&-\frac{94-207z+337z^2}{9(1-z)}\ln z-\frac{20+12z-z^2}{6(1-z)}\ln^2z-\frac{1+z}{3}\ln^3z\\
&+\left(\frac{1214}{81}-\frac{67}{6}\zeta_2-\frac{77}{9}\zeta_3+5\zeta_4\right)\delta(1-z).
\end{aligned}
\end{equation}
\begin{equation}\label{em-p-cff}
\begin{aligned}
C_{FF}(z)={}&\frac{1+z^2}{(1-z)_+}\bigg[20\zeta_3-20\Li_3(z)+4\Li_3(1-z)-10\ln(1-z)\ln^2z\\
&\qquad-4\ln(1-z)\Li_2(1-z)+12\ln z\big(\zeta_2-\Li_2(1-z)\big)+2\ln^2(1-z)\ln z\bigg]\\
&+(1-z)\left[8\Li_2(1-z)-22-2\zeta_2-4\ln(1-z)\ln z\right]-2z\ln(1-z)\\
&+\frac{2(5-13z+16z^2)}{1-z}\ln z+\frac{3+2z-2z^2}{1-z}\ln^2z
 +\frac{1+z}{3}\ln^3z+\frac54\zeta_4\delta(1-z).
\end{aligned}
\end{equation}
\begin{equation}\label{em-p-cnf}
\begin{aligned}
 C_{Af}(z)&=-\left(\frac{28}{27}+\frac59\ln z+\frac16\ln^2z\right)\frac{1+z^2}{(1-z)_+}
 +\frac{1-z}{3}+\left(\frac{\zeta_2}{3}-\frac{145}{54}\right)\delta(1-z),\\
 C_{Ff}(z)&=\left(\frac{56}{27}+\frac{10}{9}\ln z+\frac13\ln^2z\right)\frac{1+z^2}{(1-z)_+}
 -\frac{2(1-z)}{3}\\
 &\qquad+\left(-\frac{164}{81}+\frac53\zeta_2+\frac{14}{9}\zeta_3\right)\delta(1-z).
\end{aligned}
\end{equation}
The coefficient of $T_i(-w)$ is
\begin{equation}\label{em-p-cbar}
\begin{aligned}
 C_{q\bar q}^{(2)}(z)={}&(2C_A^2-6C_F C_A+4C_F^2)\bigg\{
 -\frac{15}{2}(1-z)-\frac{3+11z}{2}\ln z\\
 &+(1+z)\big[2\Li_2(-z)+2\ln z\ln(1+z)+\zeta_2\big]+2(1-z)\Li_2(1-z)\\
 &+\frac{1+z^2}{1+z}\bigg[\frac{\ln^3z}{6}-\Li_3(z^2)-2\Li_3(-z)
 -4\Li_3\left(\frac1{1+z}\right)\\
 &\qquad+3\zeta_3+\ln z\,\Li_2(z^2)-(\ln^2z+2\zeta_2)\ln(1+z)
 +\frac23\ln^3(1+z)\bigg]\bigg\}.
\end{aligned}
\end{equation}
The pure-singlet coefficients multiply the flavor sums $T_\Sigma(w)$ and $T_\Sigma(-w)$,
\begin{equation}\label{em-p-cps}
\begin{aligned}
 \begin{pmatrix}C_{qq}^{S,(2)}(z)\\[2pt] C_{q\bar q}^{S,(2)}(z)\end{pmatrix}
 ={}&\begin{pmatrix} 2C_F-C_A/2\\[2pt] C_A-2C_F\end{pmatrix}
 \bigg\{\frac{1-z}{27z}\big[154-107z+172z^2\\
 &\qquad -36(2-z+2z^2)\Li_2(1-z)\big]\\
 &+\frac{42-42z+64z^2}{9}\ln z
 -\frac{3+3z+8z^2}{6}\ln^2z+\frac{1+z}{3}\ln^3z\bigg\}.
\end{aligned}
\end{equation}

\paragraph*{Three-gluon coefficients.} At positive $x$, the coefficients are the same for the two color tensor ($c_\pm$) projections,
\begin{equation}\label{em-p-cgdecomp}
\begin{aligned}
 C_{qY_+}^{(2)}(z)=C_{qY_-}^{(2)}(z)=C_{qY}^{(2)}(z)&=C_A C_{Y,A}(z)+C_F C_{Y,F}(z),\\
 C_{qG_+}^{(2)}(z)=C_{qG_-}^{(2)}(z)=C_{qG}^{(2)}(z)&=C_A C_{G,A}(z)+C_F C_{G,F}(z).
\end{aligned}
\end{equation}
The two color terms for $Y_\eta$ are
\begin{equation}\label{em-p-cya}
\begin{aligned}
 C_{Y,A}(z)={}&\frac{77-198z+504z^2-437z^3}{54z}
 +\frac{51-51z+172z^2}{36}\ln z\\
 &+\frac{6+9z-20z^2}{24}\ln^2z+\frac{5+2z+8z^2}{24}\ln^3z\\
 &-\frac{z(5-4z)}2\ln(1-z)
 +z(1-z)\big[\zeta_2+\ln^2(1-z)\big]\\
 &-\frac{(1-z)(2-4z+11z^2)}{3z}\Li_2(1-z)\\
 &+[z^2+(1-z)^2]\bigg[\Li_3(1-z)-\ln(1-z)\Li_2(1-z)\\
 &\hspace{41mm}+\frac16\ln^3(1-z)-\frac72\zeta_3\bigg].
\end{aligned}
\end{equation}
\begin{equation}\label{em-p-cyf}
\begin{aligned}
 C_{Y,F}(z)={}&-\frac{13-51z+48z^2}{4}+\frac{8+15z+8z^2}{4}\ln z\\
 &+\frac{1+12z-8z^2}{8}\ln^2z-\frac{1-2z+4z^2}{12}\ln^3z
 +\frac{z(5-4z)}2\ln(1-z)\\
 &+z(1-z)\big[2\Li_2(1-z)-2\Li_2(z)-\ln^2(1-z)\big]\\
 &+[z^2+(1-z)^2]\bigg[8\zeta_3+\zeta_2\ln z-\Li_3(z)-\Li_3(1-z)\\
 &\qquad-\frac16\ln^3(1-z)
 +\ln\frac{1-z}{z}\left(\Li_2(1-z)+\frac12\ln z\ln(1-z)\right)\bigg].
\end{aligned}
\end{equation}
Those for $G_\eta$ follow from
\begin{equation}\label{em-p-cg}
\begin{aligned}
 C_{G,A}(z)&=C_{Y,A}(z)+3z(1-z)\left[2\ln(1-z)-\ln^2(1-z)-\frac32\right],\\[4pt]
 C_{G,F}(z)&=C_{Y,F}(z)-6z^2\ln z\\
 &\quad+3z(1-z)\left[2\Li_2(z)+\ln^2(1-z)-2\ln(1-z)+3-\frac52\zeta_2\right].
\end{aligned}
\end{equation}

\subsection*{Off-diagonal non-singlet lines}

In this case, the momentum space variables entering the twist-$3$ inputs are restricted along the two lines in the two-dimensional momentum fraction space $(u,w)$ with conditions $u+w=x$ and $uw<0$. On the first line, $z=x/w$ and on the second, $z=x/u$. Both use $|x|<z<1$. For either sign of $x$, their contribution is
\begin{equation}\label{em-l-match}
\begin{aligned}
F_i^{\rm line}(x)
={}&a_s^2\int_{|x|}^1\frac{\dd z}{z}\Bigg[
\boldsymbol C_{q,w}^{(2)}(z)\cdot
\begin{pmatrix} T_i+\Delta T_i\\ T_i-\Delta T_i\end{pmatrix}
\left(-x,x-\frac{x}{z},\frac{x}{z}\right)\\
&\quad+\boldsymbol C_{q,u}^{(2)}(z)\cdot
\begin{pmatrix} T_i+\Delta T_i\\ T_i-\Delta T_i\end{pmatrix}
\left(-x,\frac{x}{z},x-\frac{x}{z}\right)\Bigg].
\end{aligned}
\end{equation}
The upper and lower components multiply $T_i+\Delta T_i$ and $T_i-\Delta T_i$, respectively. The coefficients involve 
the Nielsen polylogarithm
\begin{equation}
 S_{1,2}(z)=\frac12\int_0^z\frac{\dd t}{t}\ln^2(1-t).
\end{equation}

\paragraph*{The $w$ line.} On the open interval the color decomposition is
\begin{equation}\label{em-l-w}
\begin{aligned}
4(1-z)\,\boldsymbol C_{q,w}^{(2)}(z)
={}&C_A^2\boldsymbol C_{w,AA}(z)+C_A(C_A-2C_F)\boldsymbol C_{w,AF}(z)\\
&+(C_A-2C_F)^2\boldsymbol C_{w,FF}(z)+C_A n_f\boldsymbol C_{w,Af}(z).
\end{aligned}
\end{equation}
\begin{equation}\label{em-l-waa}
\begin{aligned}
\boldsymbol C_{w,AA}(z)
={}&\bigg[2S_{1,2}(z)+26\zeta_3+6\big(\Li_2(z)-\zeta_2\big)-\frac{793}{27}\\
&\qquad+2(2\ln z-1)\ln(1-z)\bigg]\begin{pmatrix}1\\z\end{pmatrix}
+\begin{pmatrix}(19z-63)/9\\ (1-z)\ln(1-z)\end{pmatrix}\\[3pt]
&+\frac{z\ln z}{18(1-z)}
\begin{pmatrix}45\ln z-42\\ z(46+57\ln z+6\ln^2z)\end{pmatrix}.
\end{aligned}
\end{equation}
\begin{equation}\label{em-l-waf}
\begin{aligned}
\boldsymbol C_{w,AF}(z)
={}&\bigg[6\big(S_{1,2}(z)-\zeta_3\big)+5-2\ln z\\
&\qquad+2\big(2\ln(1-z)-1\big)\big(\Li_2(z)-\zeta_2\big)\bigg]\begin{pmatrix}1\\z\end{pmatrix}\\
&+\begin{pmatrix}3(1+z)\\(1-z)\ln(1-z)\end{pmatrix}
+\frac{z\ln z}{6(1-z)}\begin{pmatrix}66+9\ln z+2\ln^2z\\ z(30+3\ln z+2\ln^2z)\end{pmatrix}.
\end{aligned}
\end{equation}
\begin{equation}\label{em-l-wff}
\boldsymbol C_{w,FF}(z)
=-2\begin{pmatrix}2+3z\\z\end{pmatrix}
-\frac{2\ln z}{1-z}\begin{pmatrix}1+4z+z\ln z+\frac{z}{3}\ln^2z\\ z\end{pmatrix}.
\end{equation}
\begin{equation}\label{em-l-wnf}
\boldsymbol C_{w,Af}(z)
=\frac{8}{27}\begin{pmatrix}11-6z\\11z\end{pmatrix}
-\frac{z\ln z}{9(1-z)}\begin{pmatrix}24+9\ln z\\2z(4+3\ln z)\end{pmatrix}.
\end{equation}

\paragraph*{The $u$ line.} There is no $C_A^2$ term on this line. With $\boldsymbol P_{q,u}^{(0)}$ the one-loop evolution kernel on the same line, the coefficient is
\begin{equation}\label{em-l-u}
\begin{aligned}
\boldsymbol C_{q,u}^{(2)}(z)
={}&\frac{C_A(C_A-2C_F)}{4}\boldsymbol C_{u,AF}(z)
+\frac{(C_A-2C_F)^2}{4}\boldsymbol C_{u,FF}(z)
+\frac{22}{27}n_f\,\boldsymbol P_{q,u}^{(0)}(z),\\
\boldsymbol P_{q,u}^{(0)}(z)
={}&(2C_F-C_A)\begin{pmatrix}z-1\\z\end{pmatrix}.
\end{aligned}
\end{equation}
\begin{equation}\label{em-l-uaf}
\begin{aligned}
\boldsymbol C_{u,AF}(z)
={}&\bigg[6S_{1,2}(z)-26\zeta_3+\frac{901}{27}
+2\big(2\ln(1-z)-3\big)\big(\Li_2(z)-\zeta_2\big)\\
&\qquad+2\ln z\big(\ln z-1-2\ln(1-z)\big)
+\ln^2(1-z)\left(1-\frac{\ln(1-z)}3\right)\bigg]\begin{pmatrix}z-1\\z\end{pmatrix}\\
&+\begin{pmatrix}13z-7+2\ln z(\ln z-2)\\ \ln(1-z)\end{pmatrix}
+\frac{z\ln z}{1-z}\begin{pmatrix}3(2+\ln z)\\2(2-\ln z)\end{pmatrix}.
\end{aligned}
\end{equation}
\begin{equation}\label{em-l-uff}
\begin{aligned}
\boldsymbol C_{u,FF}(z)
={}&\bigg[2S_{1,2}(z)+6\zeta_3+2\big(\Li_2(z)-\zeta_2\big)-3+2\ln\frac{z}{1-z} \\
&\qquad+\ln^2(1-z)\left(1-\frac{\ln(1-z)}3\right)\bigg]
\begin{pmatrix}z-1\\z\end{pmatrix}
+\begin{pmatrix}5-7z-\dfrac{2z\ln z}{1-z}\\[4pt]\ln(1-z)\end{pmatrix}.
\end{aligned}
\end{equation}

\paragraph*{Endpoint at $z=1$.} Only the coefficient function convolved with the vector projection $T_i$ on the $w$ line needs a plus prescription. Add the two components of $\boldsymbol C_{q,w}^{(2)}$ and replace their singular part by
\begin{equation}\label{em-l-sing}
\left.C_{q,w;T}^{(2)}(z)\right|_{\rm sing}
=\left[C_A^2\left(14\zeta_3-\frac{431}{27}\right)+\frac{56}{27}C_A n_f\right]\frac1{(1-z)_+}
-C_A^2\left[\frac{\ln(1-z)}{1-z}\right]_+ .
\end{equation}
For $k=0,1$ the prescription on the physical interval is
\begin{equation}
\begin{aligned}
\int_{|x|}^{1}\dd z\,\left[\frac{\ln^k(1-z)}{1-z}\right]_+\phi(z)
={}&\int_{|x|}^{1}\dd z\,\frac{\ln^k(1-z)}{1-z}\,[\phi(z)-\phi(1)]+\frac{\ln^{k+1}(1-|x|)}{k+1}\,\phi(1).
\end{aligned}
\end{equation}
Here $\phi$ includes the matrix element and the factor $1/z$ in Eq.~\eqref{em-l-match}. The axial-vector contribution associated with $\Delta T_i$ on the $w$ line and both vector and axial-vector contributions on the $u$ line are ordinary improper integrals. The contact term at the intersection is already in $F_i^{\rm pole}$.

\subsection*{Two-dimensional distributions}

For $0<x<1$ the remaining two-loop contribution is
\begin{equation}\label{em-d-master}
F_i^{\rm 2D}(x)
=a_s^2\left\{\operatorname{FP}_x[\mathcal I_i(x)+\mathcal D_i(x)]
 +\sum_{m=1}^{n_f}\mathcal S_m(x)+\sum_{\eta=\pm1}\mathcal G_\eta(x)\right\},
\end{equation}
where ${\rm FP}$ denotes the finite-part prescription which acts only on the non-singlet sum $\mathcal I_i+\mathcal D_i$. The pure-singlet sum includes $m=i$ once. 
For $x<0$, use $|x|$ for the coefficient functions and
integration limits, and reverse the
signs of all three momentum fractions entering $T_m$ and
$\Delta T_m$. 
For the three-gluon terms use $\eta\,\mathcal G_\eta(|x|)$ without changing the arguments of the inputs.

Let $v=u+w$ and $p_{qg}(z)=z^2+(1-z)^2$. On the triangle $x<u<1$, $0<w<1-u$, set $z=x/u$ and use the four orderings
\begin{equation}\label{em-d-order}
 \xi_1=(w,u,-v),\quad \xi_2=(w,-v,u),\quad
 \xi_3=(-v,w,u),\quad \xi_4=(-v,u,w).
\end{equation}
Write $T_{m,k}=T_m(\xi_k)$ and $\Delta_{m,k}=\Delta T_m(\xi_k)$. The kernels on this triangle use the real functions
\begin{equation}\label{em-d-letters}
 V=\ln\frac{u(v-x)}{v(u-x)},\qquad W=\ln\frac{uw}{(u-x)(w+x)},\qquad
 \gamma=\ln\frac{(u-x)(w+x)}{x(v-x)} .
\end{equation}
\begin{equation}\label{em-d-basis}
\begin{aligned}
 U&=\Li_2\!\left(\frac{x(u-x)}{(v-x)(w+x)}\right)-\frac{\gamma^2}{2}-\zeta_2,\qquad
 D=U-\gamma(V-W),\\
 E&=\tfrac12(V-W+\gamma)^2+\zeta_2,\\
 Y&=\Li_2\!\left(\frac{xw}{u(v-x)}\right)-U+\tfrac12(V-2W)(V+2\gamma),\\
 Z&=Y-\Li_2\!\left(\frac{w(u-x)}{u(w+x)}\right)-\tfrac12(V+\gamma)(V+\gamma-2W).
\end{aligned}
\end{equation}
Here $Y$ without a subscript is a scalar function, not to be confused with the gluon distribution.

\paragraph*{Non-singlet contribution.} In $\Omega=\{(u,w)\mid\max(|u|,|w|,|v|)\leq1\}$ write $T=T_i(-v,u,w)$ and $\Delta=\Delta T_i(-v,u,w)$. The symbol $\mathbf 1$ denotes the indicator of the stated region. With $z=x/u$ in the first term, the integral over $\Omega$ is
\begin{equation}\label{em-d-strip}
\begin{aligned}
\mathcal I_i(x)={}&\frac12\int_\Omega\frac{\dd u\,\dd w}{u}\Bigg\{
 \frac{\mathbf1_{u>x,\,w<0}}{N_c^2 w}(1-z)
 \left[\frac{u((2z-1)T-\Delta)}{v-x}-2(2z-1)T\right]\\
&+\mathbf1_{w>x,\,v<x}\bigg[
 C_A^2\left(\frac{1}{v-x}+\frac{p_{qg}(x/w)}{u}\right)(T+\Delta)\\
&\qquad+C_A^2\left(\frac{x}{w(v-x)}+\frac{1}{u}\right)(T-\Delta)\\
&\qquad+\big[1+p_{qg}(x/w)\big]\left(2C_F C_A\frac{T-\Delta}{w}-\frac{T+\Delta}{v}\right)\bigg]\Bigg\}.
\end{aligned}
\end{equation}
The second integral uses the four orderings in Eq.~\eqref{em-d-order},
\begin{equation}\label{em-d-cone}
\mathcal D_i(x)=-\frac12\int_x^1\dd u\int_0^{1-u}\dd w
\sum_{k=1}^4\sum_{\lambda=\pm1}
\frac{D_{k,\lambda}(x,u,w)}{(\xi_k)_2}\left(T_{i,k}+\lambda\Delta_{i,k}\right).
\end{equation}
The denominators $(\xi_k)_2$ for $k=1,\cdots,4$ are $u,-v,w,u$, respectively. The color factors are
\begin{equation}\label{em-d-color}
\begin{aligned}
D_{1,\pm}&=\frac{D_{1,\pm}^{[-2]}}{N_c^2},&
D_{2,\pm}&=\frac{D_{2,\pm}^{[-2]}}{N_c^2}+D_{2,\pm}^{[0]},\\
D_{3,\pm}&=D_{3,\pm}^{[0]}+C_F C_A D_{3,\pm}^{FA},&
D_{4,\pm}&=\frac{D_{4,\pm}^{[-2]}}{N_c^2}
 +\left(1+\frac1{N_c^2}\right)D_{4,\pm}^{[0]} .
\end{aligned}
\end{equation}

To define $\operatorname{FP}_x$, let $\boldsymbol y$ be the actual input triplet in each term of Eqs.~\eqref{em-d-strip} and \eqref{em-d-cone}. Average over the full integrand with variables $(y_1,y_2,y_3)$, 
including its support and matrix element, with its value at $(-y_3,-y_2,-y_1)$. Under this reflection, $T_i$ is even and $\Delta T_i$ is odd. Impose a common cutoff $|y_1|,|y_3|>\varepsilon x$ on both $\mathcal I_i$ and $\mathcal D_i$ and combine the original and reflected contributions before taking $\varepsilon\to0^+$. At fixed $y_2\ne0$, integrating over $y_3$ requires both cuts to regulate singularities at $y_1=-x,y_3=x$ due to $y_1\leftrightarrow-y_3$
\begin{equation}\label{em-cuts}
 |y_3-x|>\delta x,\qquad |y_1+x|>\delta x\, ,
\end{equation}
Take the constant term as $\delta\to0^+$. Then integrate over $|y_2|>\rho x$ and take the constant term as $\rho\to0^+$. 
The contributions associated with the regions $w>x,\, v>x$ and $u>x,\, w>0$ are properly included into $D_{3,\pm}^{FA}$ and $D_{4,\pm}^{[-2]}$, respectively. 
No line or contact term is added here.

For the first and second orderings ($k=1,2$ in Eq.~\eqref{em-d-cone}), the coefficients of $1/N_c^2$ are
\begin{equation}
\begin{aligned}
D_{1,+}^{[-2]}={}&\frac{(2-z)w+x}{(w+x)^2}
+\frac{2(v-x)}{u(w+x)}(V-W)-\frac{z(uw+x^2)}{w(w+x)^2}(V-W+\gamma)\\[3pt]
&\quad+\frac{(1-2z)w-x}{wv}W+\frac{2z^2((u-x)^2+w(w-u+2x))}{w(w+x)^2}D\\[3pt]
&\quad+\frac{z}{v}\left[Y-\frac{(u-x)^2}{(w+x)^2}E\right]
+(1-z)\left[\frac{1-z}{w}-\frac{z}{v}\right]Z.
\end{aligned}
\end{equation}
\begin{equation}
\begin{aligned}
D_{1,-}^{[-2]}={}&\frac{1}{v}\left[1-z+\frac{w}{w+x}+\frac{zx(u-x)}{(w+x)^2}\right]
-\frac{(1+2z)w+x}{wv}W\\[3pt]
&\quad-\frac{z}{w}\left[\left(1+\frac{w^2}{(w+x)^2}\right)(V-W+\gamma)
+\frac{2x(v-x)}{v(w+x)}\gamma\right]\\[3pt]
&\quad+\frac{z}{w}\left[2zD+Y-(1-z)Z\right]
+\frac{z}{(w+x)^2}(2xD-wE)+\frac{z^2}{v}Z.
\end{aligned}
\end{equation}
\begin{equation}\label{em-d-d2p}
\begin{aligned}
D_{2,+}^{[-2]}={}&\frac{u\,p_{qg}(z)-w}{wv}
+\frac{1}{u-x}\bigg\{\frac{2u-w+z(v-x)}{w}V
-\frac{u-w+z(v-x)}{v}W\\[3pt]
&\qquad+\frac{x(2u+z(v-x))}{wv}\gamma
+\frac{u}{v}\big[E-Y+z(Z+U)\big]\bigg\}.
\end{aligned}
\end{equation}
\begin{equation}
\begin{aligned}
D_{2,-}^{[-2]}={}&-\frac{w}{u}D_{2,+}^{[-2]}+\frac{3u-w+x}{u^2}\left(V-\frac{w}{v}W\right)
+\frac{z}{w}\left[\left(1+\frac{4w}{u}\right)V+\frac{w}{v}W\right]\\[3pt]
&\quad+\frac{z}{wv}\left[\left((5+3z)w+\frac{w^2}{u}+x\right)\gamma-(u+2w-x)(U+Z)\right]\\[3pt]
&\quad+\frac{w(1+z)}{uv}(E-Y)+\frac{zv}{uw}\left[2(1-z)Z-2zD-Y\right]-\frac{2z(v-x)}{uw}.
\end{aligned}
\end{equation}
The terms independent of the value $N_c$ for the second and third orderings are
\begin{equation}
\begin{aligned}
D_{2,+}^{[0]}={}&\frac{2x(v-x+zx)}{wv(w+x)}+\frac{x}{(w+x)^2}
+\frac{u+x+xU}{v(u-x)}-\frac{3x}{(w+x)(u-x)}\\[3pt]
&\quad+\frac{(w+x)(z(v-x)-u)-wv}{(u-x)(w+x)^2}(V-W)
+\frac{z((u-x)(3uw+w^2-x^2)-2uwv)}{wv(w+x)^2}\gamma\\[3pt]
&\quad+\frac{xv}{(u-x)(w+x)^2}\left(E-\frac{2x}{w}D\right)-\frac{u^2Z}{wv(u-x)}.
\end{aligned}
\end{equation}
\begin{equation}
\begin{aligned}
D_{2,-}^{[0]}={}&-\frac{w}{u}D_{2,+}^{[0]}+\frac{2x(1-z)^2}{v(w+x)}
+\frac{v(x-w)}{u^2(w+x)}(V-W)\\[3pt]
&\quad-\frac{z((v-x)(2w+3x+zw)-wv)}{wv(w+x)}\gamma
-\frac{z(u+2w-x)}{wv}U-\frac{1+z}{v}Z.
\end{aligned}
\end{equation}
\begin{equation}
\begin{aligned}
D_{3,+}^{[0]}={}&\frac{w(E-1)}{v(w+x)}
+\frac{1}{u-x}\bigg[\frac{2u^2+wx}{wv}W+\frac{2u(v-x)}{wv}(V-W)\\[3pt]
&\qquad+\left(\frac{2ux}{wv}+\frac{zx}{w+x}\right)(V-W+\gamma)
+\frac{x}{w}\left(Z+\frac{2x}{w+x}D\right)-\frac{u}{v}Y\bigg].
\end{aligned}
\end{equation}
\begin{equation}
\begin{aligned}
D_{3,-}^{[0]}={}&\frac{w+x}{u}D_{3,+}^{[0]}+\frac{w(z(u+2w+2x)-u)}{uv(w+x)}
-\frac{2(v-x)((1+z)w+x)}{uwv}V\\[3pt]
&\quad+\left(\frac{w+2x-zw}{uv}+\frac{2w}{u(w+x)}\right)W
-\frac{z((w+x)(2xv+3uw+w^2)-2uwv)}{uwv(w+x)}(V+\gamma)\\[3pt]
&\quad+\frac{w+x+2zw}{uv}Y-\frac{w(1+z)}{uv}E
-\frac{2z^2(u-w)}{uw}D-\frac{z(ux+vw+(1-2z)w^2)}{uwv}Z.
\end{aligned}
\end{equation}
The term proportional to $C_F C_A$ in the third ordering and the term proportional to $1/N_c^2$ in the fourth are given by
\begin{equation}\label{em-d-d3fa}
\begin{pmatrix}D_{3,+}^{FA}\\D_{3,-}^{FA}\end{pmatrix}
=2\left[p_{qg}\!\left(\frac{x}{v}\right)-p_{qg}(z)\right]
\begin{pmatrix}1/v\\1/u\end{pmatrix}.
\end{equation}
\begin{equation}\label{em-d-d4inv}
\begin{pmatrix}D_{4,+}^{[-2]}\\D_{4,-}^{[-2]}\end{pmatrix}
=-\big[1+p_{qg}(z)\big]\begin{pmatrix}1/v\\1/w\end{pmatrix}.
\end{equation}
The remaining terms in the fourth ordering carry a single factor $1+1/N_c^2$,
\begin{equation}
\begin{aligned}
D_{4,+}^{[0]}={}&\frac{(2-z)v-x}{v(v-x)}
+\frac{(1-2z)w-x}{wv}\left[V+(1-z)Z\right]\\[3pt]
&\quad+\frac{z(u-x)}{v(v-x)}(V-W-\gamma)-\frac{zx}{wv}\gamma
+\frac{2(w+zx)}{uw}D+\frac{w}{u(v-x)}E+\frac{z}{w}Y\\[3pt]
&\quad-\frac{wv(2u+w-2x)-x(u-x)^2}{uwv(v-x)}U.
\end{aligned}
\end{equation}
\begin{equation}
\begin{aligned}
D_{4,-}^{[0]}={}&\frac{(1-z)(v(2u+w-2x)+2x^2)+wv}{wv(v-x)}
-\frac{(1+2z)w+x}{wv}W\\[3pt]
&\quad-\frac{2wv+x(u-x)}{uw(v-x)}(V-W-\gamma)
-\frac{x(u+4w+x)+2wv}{uwv}\gamma\\[3pt]
&\quad+\frac{2z^2}{w}(D+Z)+\frac{z}{v}\left(Y+\frac{x}{v-x}E-\frac{w+x}{w}Z\right)
-\frac{z(x(2u+w-2x)-wv)}{wv(v-x)}U .
\end{aligned}
\end{equation}

\paragraph*{Pure-singlet contribution.} For each input flavor $m$ the two orderings $\xi_1$ and $\xi_4$ have opposite signs for the axial-vector projection. The longitudinal quark current couples only to $T_m$,
\begin{equation}\label{em-d-psaction}
\begin{aligned}
\mathcal S_m(x)={}&\int_x^1\frac{\dd u}{u^2}\Bigg\{
 \left(2C_F-\frac{C_A}{2}\right)\int_0^{1-u}\dd w\,
 \left[K_T^S T_{m,1}+K_\Delta^S\Delta_{m,1}\right]\\
 &+(C_A-2C_F)\bigg[\int_0^{1-u}\dd w\,
 \left[K_T^S T_{m,4}-K_\Delta^S\Delta_{m,4}\right]\\
 &\hspace{29mm}-2z(1-z)(1-2z)\int_{u-1}^1\dd w\,T_m(u-w,-u,w)\bigg]\Bigg\}.
\end{aligned}
\end{equation}
The two quark kernels are fixed by
\begin{equation}\label{em-d-psdelta}
\begin{aligned}
 K_\Delta^S={}&\frac{u}{v}\Big\{p_{qg}(z)(1+W+Y-E)
     +2z\big[2-2z(1+W)+(1-2z)\gamma\big]\Big\}\\
 &+\frac{2}{w}\Big\{xz(Y+2D)-(u-x)\big[(1-z)V+z\gamma\big]\Big\}.
\end{aligned}
\end{equation}
\begin{equation}\label{em-d-pssum}
\begin{aligned}
 \frac{K_T^S+K_\Delta^S}{2}={}&\frac{v}{u}K_\Delta^S
 +2z\Bigg\{(1-2z)\Big[V-(1-2z)\gamma+2(1-z)(Z+D)\Big]\\
 &\quad+\frac{w+x}{w}\Big[2(1-z)\gamma-Y-2D\Big]\\
 &\quad-\frac{u+2w}{v}\Big[4(1-z)+(1-3z)W-2z^2\gamma\Big]\Bigg\}.
\end{aligned}
\end{equation}
These are ordinary improper integrals. Combine the terms proportional to $1/w$ in each kernel before implementing the lower integration limit $w\to0^+$. The current term covers the full interval $u-1<w<1$.

\paragraph*{Three-gluon contribution.} 

   For $u,w>0$ and $x<v<1$, we set $t=x/v$.
   For fixed $\eta$, we use the shorthand notation
   \begin{equation}\label{em-d-gginput}
    G=G_\eta(-v,u,w),\quad Y_1=Y_\eta(w,-v,u),\quad
    Y_2=Y_\eta(-v,u,w),\quad Y_3=Y_\eta(u,w,-v).
   \end{equation}
   The cyclic identity implies $Y_1+Y_2+Y_3=0$.
 Here, for the three-gluon matrix elements, we adopt the $d$-dimensional parametrization, in which, after factoring out $-M(p^+)^3$ and the Fourier measure, the coefficient of the tensor structure in which the dual transverse spin vector carries the index of the $j$th gluon is $G/(4-2\epsilon)+Y_j/(1-2\epsilon)$, with $j=1,2,3$. Here $M$ and $p^+$ are the hadron mass and plus-momentum, respectively.  For details of the $d$-dimensional parametrization, see Ref.~\cite{Scimemi:2019gge}.
 
The integral for one color tensor is
\begin{equation}\label{em-d-ggfull}
\begin{aligned}
 \mathcal G_\eta(x)={}&\int_0^1\dd w\int_0^{\min(w,1-w)}
 \frac{\dd u}{2uwv}\,\mathbf1_{v>x}\Big\{
 (2C_F-C_A)\left[K_\eta(u,w)+K_\eta(w,u)\right]\\
 &\hspace{20mm}-\eta C_A\left[\mathbf1_{u>x}R_\eta(u,w)
 +\mathbf1_{w>x}R_\eta(w,u)\right]\Big\},
\end{aligned}
\end{equation}
The exchange $u\leftrightarrow w$ in $K_\eta(w,u)$ and $R_\eta(w,u)$ acts on both the coefficient functions and the nonperturbative inputs, sending 
$(G,Y_{1},Y_{2},Y_{3})$ to $-\eta(G,Y_{1},Y_{3},Y_{2})$.

For $u<x<v$ the rational kernel is
\begin{equation}\label{em-d-gglow}
\begin{aligned}
 K_\eta(u,w)={}&(1-t)\Bigg\{t\left[1+(1+\eta)\frac wv(1-2t)\right](G+Y_1)\\
 &-\frac{G-2Y_3}{2}-\frac{v}{2w}\left[p_{qg}(t)(G-2Y_1)+3t(1-t)G\right]\Bigg\}.
\end{aligned}
\end{equation}
For $x<u$ set $z=x/u$. The same kernel then reads
\begin{equation}\label{em-d-gghigh}
\begin{aligned}
 K_\eta(u,w)={}&\left[t(1-t)\left(1-2z+(1+\eta)\frac wv(1-2t)\right)+\eta(1-z)\right](G+Y_1)\\
 &+(1-z)\left[\frac uv\left(2z^2+\eta p_{qg}(z)\right)
 +2z\left(\eta+(1+\eta)\left(\frac wu(1-2z)-z\right)\right)\right](G+Y_2)\\
 &+\frac{3G}{2}\left[zt(z-t)-\eta(1-z)\left(1+\frac uv(1-z+z^2)\right)\right].
\end{aligned}
\end{equation}
The coefficient of $-\eta C_A$ in Eq.~\eqref{em-d-ggfull} uses
\begin{equation}\label{em-d-ggadj}
\begin{aligned}
 R_\eta(u,w)={}&(G+Y_2)R_2(u,w)+\frac{G-2Y_3}{2}R_3(u,w)\\
 &+\frac{3G}{2}\left[\frac{w(u-x)}{v(x+w)}(W-1)
 +\left(\frac{x}{x+w}-\frac{2zx}{w}\right)(V+\gamma)
 +\frac{2x(1-z)}{v}\right].
\end{aligned}
\end{equation}
The two functions in this expression are
\begin{equation}\label{em-d-ggtwo}
\begin{aligned}
 R_2(u,w)={}&-\frac{w}{2u}\left(K_T^S+K_\Delta^S\right)
 +2p_{qg}(z)(V-W)-2z(V+\gamma)+6z(1-z)\frac wv\\
 &+(1-z)(1-2z)E-(1-2z)^2Y-z(1-2z)(3-2z)Z+4z^2(1-z)D\\
 &+\frac uv\left[1-W-2z(1-z)\left(Y-E-(1-z)Z\right)\right]\\
 &+\frac uw p_{qg}(z)\left[2(V+z\gamma)+z(Z+2D)\right]\\
 &-\frac{x}{x+w}\left[1+V-W+\gamma+(1-z)(2D+E)\right].
\end{aligned}
\end{equation}
\begin{equation}\label{em-d-ggthree}
\begin{aligned}
 R_3(u,w)={}&2z+\frac{2w}{v}
 +2\left(5z-2+\frac wu\right)(V-W)+4z(1-2z)W\\
 &+z\left(1-4z+\frac x{x+w}\right)(1+V-W+\gamma)
 +\frac{x(1-z)}{x+w}(2D+E)\\
 &+(1-2z)\left[2(Y-E)+Z\right]+zE+4z^2(2Y-E+2D)\\
 &-\frac uv\left[2(1-2z)W+4z(1-z)^2\gamma+(1-2z)^2(Y-E)+(1-z)Z\right]\\
 &+\frac uw\left[4z^2(Y+2D)-z(Z+2D)-2(1-2z)V-2z(1-2z^2)\gamma\right].
\end{aligned}
\end{equation}
In $R_2$, both quark kernels $K_T^S$ and $K_\Delta^S$ defined in Eq.~\eqref{em-d-pssum} are evaluated with the argument $(x,u,w)$, without a color factor or a flavor sum. Putting all pieces together, the $1/u$ subtraction terms cancel as $u\to0^+$, so this integral needs no additional plus distribution or diagonal term.

\section*{II. Evolution kernels}

For $0<|x|<1$, the quark QS function obeys
\begin{equation}\label{ev-general}
\begin{aligned}
 \frac{\dd T_i(-x,0,x;\mu)}{\dd\ln\mu^2}
 &=\sum_A\int[\dd y] \,P_{iA}(x,\boldsymbol y;\mu)\,\Phi_A(\boldsymbol y;\mu),\\
 P_{iA}&=a_s P_{iA}^{(0)}+a_s^2 P_{iA}^{(1)}+\mathcal O(a_s^3).
\end{aligned}
\end{equation}
The kernels are independent of the rapidity scale $\zeta$. The soft-gluon pole and the two off-diagonal branches contribute at both orders. The two-dimensional terms first enter at two loops.

For $x<0$, one needs to evaluate the pole and two-dimensional terms at $|x|$ in the integration limits and evolution kernels, and reverse all three arguments of each quark distribution input. For a gluon term, one needs to multiply the positive-$x$ result by $\eta$ instead. The line integral below applies directly to both $x>0$ and $x<0$. 

\subsection*{Soft-gluon pole}

For $0<x<1$, the part supported on $u=0$ acts on the diagonal inputs in Eq.~\eqref{em-diagonal-inputs}. With $z=x/w$ and all kernels evaluated at $z$, it reads
\begin{equation}\label{ev-p-evol}
\begin{aligned}
\left.\frac{\dd T_i(x;\mu)}{\dd\ln\mu^2}\right|_{\rm pole}
={}&\int_x^1\frac{\dd w}{w}\Big\{
 [a_s P_{qq}^{(0)}+a_s^2 P_{qq}^{(1)}]T_i(w)
 +a_s^2 P_{q\bar q}^{(1)}T_i(-w)\\
&\qquad +a_s^2[P_{qq}^{S,(1)}T_\Sigma(w)+P_{q\bar q}^{S,(1)}T_\Sigma(-w)]\Big\}\\
&+\sum_{\eta=\pm1}\int_x^1\frac{\dd w}{w^2}
 [a_s P_{qG}^{(0)}+a_s^2 P_{qG}^{(1)}]\,[G_\eta(w)+Y_\eta(w)] .
\end{aligned}
\end{equation}
At one loop the kernels are
\begin{equation}\label{ev-p-lo}
\begin{aligned}
 P_{qq}^{(0)}&=(2C_F-C_A)\frac{1+z^2}{(1-z)_+}+(3C_F-2C_A)\delta(1-z),&
 P_{qG}^{(0)}&=P_{qY}^{(0)}=\tfrac12[z^2+(1-z)^2].
\end{aligned}
\end{equation}
At two loops the kernel multiplying $T_i(w)$ is
\begin{equation}\label{ev-p-pqsplit}
 P_{qq}^{(1)}(z)=C_A^2 P_{AA}(z)+C_F C_A P_{FA}(z)+C_F^2 P_{FF}(z)
 +C_A n_f P_{Af}(z)+C_F n_f P_{Ff}(z).
\end{equation}
\begin{equation}\label{ev-p-paa}
\begin{aligned}
 P_{AA}(z)={}&-\left(\frac{67}{9}-2\zeta_2+\frac{11}{3}\ln z\right)\frac{1+z^2}{(1-z)_+}
 -\frac{31}{3}(1-z)-2\ln z\\
 &-\frac{1+z}{2}\ln^2z+\left(2\zeta_3-\frac{137}{9}\right)\delta(1-z).
\end{aligned}
\end{equation}
\begin{equation}\label{ev-p-pfa}
\begin{aligned}
 P_{FA}(z)={}&\left(\frac{134}{9}-4\zeta_2+\frac{31}{3}\ln z+4\ln z\ln(1-z)\right)\frac{1+z^2}{(1-z)_+}\\
 &+\frac{92}{3}(1-z)+7(1+z)\ln z+2(1+z)\ln^2z\\
 &+\left(\frac{17}{6}+\frac{44}{3}\zeta_2-12\zeta_3\right)\delta(1-z).
\end{aligned}
\end{equation}
\begin{equation}\label{ev-p-pff}
\begin{aligned}
 P_{FF}(z)={}&-\big[8\ln(1-z)+6\big]\ln z\,\frac{1+z^2}{(1-z)_+}
 -20(1-z)-(6+14z)\ln z\\
 &-2(1+z)\ln^2z+\left(\frac32-12\zeta_2+24\zeta_3\right)\delta(1-z).
\end{aligned}
\end{equation}
\begin{equation}\label{ev-p-panf}
 P_{Af}(z)=\left(\frac{10}{9}+\frac23\ln z\right)\frac{1+z^2}{(1-z)_+}
 +\frac43(1-z)+\frac{23}{9}\delta(1-z).
\end{equation}
\begin{equation}\label{ev-p-pfnf}
 P_{Ff}(z)=-\left(\frac{20}{9}+\frac43\ln z\right)\frac{1+z^2}{(1-z)_+}
 -\frac83(1-z)-\frac{1+8\zeta_2}{3}\delta(1-z).
\end{equation}
The kernel for $T_i(-w)$ is
\begin{equation}\label{ev-p-pbar}
\begin{aligned}
 P_{q\bar q}^{(1)}(z)={}&(-4C_A^2+12C_F C_A-8C_F^2)
 \bigg\{2(1-z)+(1+z)\ln z\\
 &+\frac{1+z^2}{1+z}\left[
 -2\Li_2(-z)-2\ln z\ln(1+z)+\frac12\ln^2z-\zeta_2
 \right]\bigg\}.
\end{aligned}
\end{equation}
The pure-singlet kernels for $T_\Sigma(w)$ and $T_\Sigma(-w)$ are
\begin{equation}\label{ev-p-pps}
\begin{aligned}
 \begin{pmatrix}P_{qq}^{S,(1)}(z)\\[2pt]P_{q\bar q}^{S,(1)}(z)\end{pmatrix}
 ={}&\begin{pmatrix}4C_F-C_A\\[2pt]2C_A-4C_F\end{pmatrix}
 \bigg[\frac{20}{9z}-2+6z-\frac{56}{9}z^2+\left(1+5z+\frac83z^2\right)\ln z-(1+z)\ln^2z\bigg].
\end{aligned}
\end{equation}
For each gluon distribution defined by contracting with the color tensor $c_\eta^{abc}$, the two projections $G_\eta$ and $Y_\eta$ have the same kernel,
\begin{equation}\label{ev-p-pg}
\begin{aligned}
 P_{qG}^{(1)}(z)=P_{qY}^{(1)}(z)
 ={}&C_A\bigg[\frac{10}{9z}-\frac{11}{2}+\frac{35}{2}z-\frac{109}{9}z^2
 +\left(-2+\frac z2+\frac{22}{3}z^2\right)\ln z\\
 &\quad-\frac{5+2z+8z^2}{4}\ln^2z-4z(1-z)\ln(1-z)\\
 &\quad+[z^2+(1-z)^2]\big(\zeta_2-\ln^2(1-z)\big)\bigg]\\
 &+C_F\bigg[7-\frac{29}{2}z+10z^2+\left(\frac32-2z+4z^2\right)\ln z\\
 &\quad+\frac{1-2z+4z^2}{2}\ln^2z+4z(1-z)\ln(1-z)\\
 &\quad+[z^2+(1-z)^2]\big(\ln^2(1-z)-2\ln z\ln(1-z)-2\zeta_2\big)\bigg].
\end{aligned}
\end{equation}

\subsection*{Off-diagonal non-singlet lines}

On the two branches of $u+w=x$ with $uw<0$, the kernels act on the same quark projections as in Eq.~\eqref{em-l-match}. Their contribution is
\begin{equation}\label{ev-l-evol}
\begin{aligned}
\left.\frac{\dd T_i(-x,0,x;\mu)}{\dd\ln\mu^2}\right|_{\rm line}
={}&\int_{|x|}^1\frac{\dd z}{z}\sum_{n=0}^1 a_s^{n+1}
\Bigg[
\boldsymbol P_{q,w}^{(n)}(z)\cdot
\begin{pmatrix}T_i+\Delta T_i\\ T_i-\Delta T_i\end{pmatrix}
\left(-x,x-\frac{x}{z},\frac{x}{z}\right)\\
&\qquad+
\boldsymbol P_{q,u}^{(n)}(z)\cdot
\begin{pmatrix}T_i+\Delta T_i\\ T_i-\Delta T_i\end{pmatrix}
\left(-x,\frac{x}{z},x-\frac{x}{z}\right)
\Bigg].
\end{aligned}
\end{equation}
The one-loop kernels are
\begin{equation}\label{ev-l-lo}
 \boldsymbol P_{q,w}^{(0)}(z)=\frac{C_A}{(1-z)_+}\begin{pmatrix}1\\z\end{pmatrix},
 \qquad
 \boldsymbol P_{q,u}^{(0)}(z)=(2C_F-C_A)\begin{pmatrix}z-1\\z\end{pmatrix}.
\end{equation}

\paragraph*{The $w$ branch.} For $z=x/w$, the two-loop color decomposition is
\begin{equation}\label{ev-l-w}
\begin{aligned}
\boldsymbol P_{q,w}^{(1)}(z)
={}&C_A^2\boldsymbol P_{w,AA}(z)+C_A(C_A-2C_F)\boldsymbol P_{w,AF}(z)\\
&+(C_A-2C_F)^2\boldsymbol P_{w,FF}(z)+C_A n_f\boldsymbol P_{w,Af}(z).
\end{aligned}
\end{equation}
\begin{equation}\label{ev-l-aa}
\begin{aligned}
\boldsymbol P_{w,AA}(z)
={}&-\left[\frac{\ln(1-z)}{1-z}\right]_+
\begin{pmatrix}1\\z\end{pmatrix}\\
&+\frac{1}{(1-z)_+}\bigg\{
\left[\frac{59}{18}-3\zeta_2+\Li_2(z)\right]\begin{pmatrix}1\\z\end{pmatrix}
+\frac{3+z}{6}\begin{pmatrix}1\\0\end{pmatrix}\\
&\hspace{31mm}
-\frac{z\ln z}{2(1-z)}
\begin{pmatrix}5\\[2pt]z\left(\dfrac{19}{3}+\ln z\right)\end{pmatrix}
\bigg\}.
\end{aligned}
\end{equation}
\begin{equation}
\begin{aligned}
\boldsymbol P_{w,AF}(z)
={}&\frac{1}{1-z}\bigg\{
\left[\zeta_2-\Li_2(z)-\ln z-\frac32\right]\begin{pmatrix}1\\z\end{pmatrix}
-\frac12\begin{pmatrix}2\\1-z\end{pmatrix}\\
&\hspace{31mm}
-\frac{z\ln z}{2(1-z)}\begin{pmatrix}5+\ln z\\z(3+\ln z)\end{pmatrix}
\bigg\}.
\end{aligned}
\end{equation}
\begin{equation}
\boldsymbol P_{w,FF}(z)
=\frac{1}{2(1-z)}\left[
\begin{pmatrix}5z-3-2\ln z\\-1-z\end{pmatrix}
+\frac{2z\ln z}{1-z}\begin{pmatrix}1+\ln z\\-1\end{pmatrix}
\right].
\end{equation}
\begin{equation}\label{ev-l-af}
\boldsymbol P_{w,Af}(z)
=\frac{1}{(1-z)_+}\left[
-\frac49\begin{pmatrix}1\\z\end{pmatrix}
+\frac z3\begin{pmatrix}1\\0\end{pmatrix}
+\frac{z\ln z}{1-z}\begin{pmatrix}1\\[2pt]\dfrac{2z}{3}\end{pmatrix}
\right].
\end{equation}

\paragraph*{The $u$ branch.} For $z=x/u$, the $C_A^2$ term vanishes. The closed quark loop multiplies the one-loop kernel on this branch,
\begin{equation}\label{ev-l-u}
\begin{aligned}
\boldsymbol P_{q,u}^{(1)}(z)
={}&C_A(C_A-2C_F)\boldsymbol P_{u,AF}(z)
+(C_A-2C_F)^2\boldsymbol P_{u,FF}(z)
-\frac49 n_f\,\boldsymbol P_{q,u}^{(0)}(z).
\end{aligned}
\end{equation}
\begin{equation}
\begin{aligned}
\boldsymbol P_{u,AF}(z)
={}&\left[3\zeta_2-\frac{59}{18}-\Li_2(z)-\ln z+\frac12\ln^2(1-z)\right]
\begin{pmatrix}z-1\\z\end{pmatrix}-\begin{pmatrix}1+2z+2\ln z\\[2pt]\dfrac{1-z}{2}\end{pmatrix}
-\frac{z\ln z}{1-z}\begin{pmatrix}3\\-2\end{pmatrix}.
\end{aligned}
\end{equation}
\begin{equation}
\begin{aligned}
\boldsymbol P_{u,FF}(z)
={}&\left[\frac12-\zeta_2+\Li_2(z)+\ln\frac{z}{1-z}
+\frac12\ln^2(1-z)\right]\begin{pmatrix}z-1\\z\end{pmatrix}
-\frac{1-z}{2}\begin{pmatrix}4\\1\end{pmatrix}.
\end{aligned}
\end{equation}
Only the vector projection ($T_i$) on the $w$ branch needs a plus prescription. Adding the two components of $\boldsymbol P_{q,w}^{(1)}$ gives the singular part
\begin{equation}
\begin{aligned}
\left.P_{q,w;T}^{(1)}(z)\right|_{\rm sing}
={}&\left[C_A^2\left(\frac{116}{9}-4\zeta_2\right)-\frac{20}{9}C_A n_f\right]\frac{1}{(1-z)_+}
-2C_A^2\left[\frac{\ln(1-z)}{1-z}\right]_+ .
\end{aligned}
\end{equation}
These terms are already included in the $w$ kernel as shown explicitly in Eqs.~\eqref{ev-l-aa} and~\eqref{ev-l-af}. The plus distributions act on $(0,1)$, with the numerator, the input, and the factor $1/z$ understood as part of the test function. The axial-vector projection on the $w$ branch and both projections on the $u$ branch are ordinary improper integrals. The contact term at $z=1$ belongs to the pole contribution.

\subsection*{Two-dimensional kernels}

For $0<x<1$, the remaining two-loop terms are
\begin{equation}\label{ev-d-master}
\begin{aligned}
 \left.\frac{\dd T_i(-x,0,x;\mu)}{\dd\ln\mu^2}\right|_{\rm 2D}
 =a_s^2\Bigg\{&\operatorname{FP}_x\big[\mathcal I_i(x)+\mathcal D_i(x)\big]+\mathcal V_i(x)+\sum_{m=1}^{n_f}\mathcal S_m(x)+\sum_{\eta=\pm1}\mathcal G_\eta(x)\Bigg\}.
\end{aligned}
\end{equation}
The kernels and convolutions below refer to evolution. The finite part extraction acts only on $\mathcal I_i+\mathcal D_i$. The non-singlet term $\mathcal V_i$ has its own endpoint subtraction. The pure-singlet sum includes the observed flavor $m=i$ once.

\paragraph*{Non-singlet contribution.} Use the orderings $\xi_k$ and quark inputs of Eq.~\eqref{em-d-order}, and write $T_{i,0}=T_i(-u,0,u)$. The iterated term is
\begin{equation}\label{ev-d-iter}
\begin{aligned}
\mathcal V_i(x)=2\int_x^1\frac{\dd u}{u}\left(1-\frac xu\right)
\Bigg\{&2T_{i,0}\ln\frac{1-u}{u}
 +\int_0^{1-u}\dd w\bigg[\frac{2(T_{i,3}-T_{i,0})}{w}
 -\frac{T_{i,3}+\Delta_{i,3}}{v}\\
 &\hspace{30mm}-\frac{1}{N_c^2 v}\left(\frac{u-w}{v}T_{i,2}+\Delta_{i,2}\right)\bigg]\Bigg\}.
\end{aligned}
\end{equation}
The $w$-integral $2(T_{i,3}-T_{i,0})/w$ is finite at $w=0$ and the explicit logarithm proportional to $T_{i,0}$ compensates the finite part of subtraction.

With $\Omega$, $T$ and $\Delta$ as in Eq.~\eqref{em-d-strip}, the first integral is
\begin{equation}\label{ev-d-strip}
\begin{aligned}
\mathcal I_i(x)={}&\int_\Omega\frac{\dd u\,\dd w}{uw}\Bigg\{
\frac{\mathbf1_{u>x}}{N_c^2}\left(1-\frac xu\right)
\bigg[\frac{(2x-u)T-u\Delta}{v-x}
-2\left(\frac{2x}{u}-1\right)T-2\Delta\bigg]\\
&+\mathbf1_{w>x}\Bigg[
 C_A^2\left(\frac{(w+x)T+(w-x)\Delta}{v-x}
 +\frac{2x}{u}\left[T-\left(1-\frac xw\right)\Delta\right]\right)\\
&\hspace{21mm}+4C_F C_A\left(1-\frac xw+\frac{x^2}{w^2}\right)(T-\Delta)
 -\frac{2}{v}\left(xT+\left(w-x+\frac{x^2}{w}\right)\Delta\right)\Bigg]\Bigg\}.
\end{aligned}
\end{equation}
Both terms $\mathbf1_{u>x}$ and $\mathbf1_{w>x}$ contribute where their supports overlap. The integral over the four orderings is
\begin{equation}\label{ev-d-cone}
\mathcal D_i(x)=\frac12\int_x^1\dd u\int_0^{1-u}\dd w
\sum_{k=1}^4\sum_{\lambda=\pm1}
\frac{D_{k,\lambda}(x,u,w)}{(\xi_k)_2}\left(T_{i,k}+\lambda\Delta_{i,k}\right).
\end{equation}
Use the same cutoffs in these two integrals ${\cal I}_i(x)$ and ${\cal D}_i(x)$. Pair the reflected densities before removing the cut $|y_1|,|y_3|>\varepsilon x$ on the first and third fractions. With the cuts in Eq.~\eqref{em-cuts}, first take the regulator-independent (constant) term in the integral over the third fraction $y_3$ and use it as input, then take the constant term in the integral over the middle fraction $y_2$.

The color decomposition of the evolution kernels is
\begin{equation}\label{ev-d-color}
\begin{aligned}
D_{1,\pm}&=\frac{D_{1,\pm}^{[-2]}}{N_c^2},&
D_{2,\pm}&=\frac{D_{2,\pm}^{[-2]}}{N_c^2}+D_{2,\pm}^{[0]},\\
D_{3,\pm}&=D_{3,\pm}^{[0]}+C_A^2D_{3,\pm}^{[2]},&
D_{4,\pm}&=\frac{D_{4,\pm}^{[-2]}}{N_c^2}
 +\left(1+\frac1{N_c^2}\right)D_{4,\pm}^{[0]} .
\end{aligned}
\end{equation}
On $x<u<1$ and $0<w<1-u$ they depend on the three logarithms with $v=u+w$
\begin{equation}\label{ev-d-logs}
 \ell_0=\ln\frac{x(v-x)^2}{w(u-x)v},\qquad
 \ell_1=\ln\frac{wu^2}{x(u-x)v},\qquad
 \ell_2=\ln\frac{(u-x)(x+w)^2}{xwv}.
\end{equation}
The terms proportional to $1/N_c^2$ in the first, second and fourth orderings are
\begin{equation}
\begin{aligned}
D_{1,+}^{[-2]} &={}-\frac{2}{v}\Big(1+\frac{(u-x)^2(2w+x)}{u(w+x)^2}\Big)+\frac{x}{uv}\Big[\ell_1 +\Big(1-\frac{2(u-x)^2}{(w+x)^2}\Big)\ell_2 \Big],\\[6pt]
D_{1,-}^{[-2]} &={}-\frac{2(uw^2+uwx+ux^2-x^3)}{uv(w+x)^2}+\frac{x}{uw}\Big[\ell_1 +\Big(1-\frac{2w^2}{(w+x)^2}\Big)\ell_2 \Big].
\end{aligned}
\end{equation}
\begin{equation}
\begin{aligned}
D_{2,+}^{[-2]} &={}-\frac{2\Big[(2u-3x)v+2x^2\Big]}{uwv}+\frac{x\ell_0 -u\ell_1 +(u-x)\ell_2 }{v(u-x)},\\[6pt]
D_{2,-}^{[-2]} &={}\frac{1}{uwv}\Big[2(v-x)(v+2x)-x^2\ell_2 -\frac{x(v-x)^2}{u-x}\ell_0 -\frac{x\Big[(u-x)v^2-xw^2\Big]}{u(u-x)}\ell_1 \Big].
\end{aligned}
\end{equation}
\begin{equation}
\begin{aligned}
D_{4,+}^{[-2]} &={}\frac{2(u-x)}{u}\left[\frac{2}{v}-\frac{1}{v-x}\right]+\frac{6x(v-x)}{uwv},\\[6pt]
D_{4,-}^{[-2]} &={}\frac{2x}{u}\left[\frac{3u+w-x}{wv}+\frac{1}{v-x}\right]-\frac{2}{w}.
\end{aligned}
\end{equation}
The third ordering also has a term proportional to $C_A^2$,
\begin{equation}
\begin{aligned}
D_{3,+}^{[2]} &={}\frac{2}{v}\left[1+\frac{xw}{(u-x)(v-x)}\right]-\frac{4x}{uw},\\[6pt]
D_{3,-}^{[2]} &={}\frac{2}{u}\left[\frac{xw}{(u-x)(v-x)}-1\right]-\frac{4x}{wv}.
\end{aligned}
\end{equation}
The $N_c$-independent terms in the second and third orderings are
\begin{equation}
\begin{aligned}
D_{2,+}^{[0]} &={}2\left[\frac{x}{v(u-x)}-\frac{uv+x^2}{uwv}+\frac{2w+x}{(w+x)^2}+\frac{x(u-2w)}{uv(w+x)}\right]\\
&\quad +\frac{x}{v(u-x)}\Big[\ell_0 +\Big(\frac{2v^2}{(w+x)^2}-1\Big)\ell_2 \Big],\\[6pt]
D_{2,-}^{[0]} &={}2\left[\frac{(u-x)^2}{uwv}+\frac{3}{v}+\frac{2w^2}{uv(w+x)}-\frac{x^2}{u(w+x)^2}-\frac{w}{(u-x)(w+x)}\right]\\
&\quad +\frac{x}{uwv(u-x)}\Big[(v-x)^2(\ell_2 -\ell_0 )-\frac{2w^2v^2}{(w+x)^2}\ell_2 \Big].
\end{aligned}
\end{equation}
\begin{equation}
\begin{aligned}
D_{3,+}^{[0]} &={}-\frac{2\Big[2(u-x)(w+x)-wx\Big]}{uv(w+x)}+\frac{1}{v(u-x)}\Big[-u\ell_1 +\frac{uw-ux-2wx}{w+x}\ell_2 \Big],\\[6pt]
D_{3,-}^{[0]} &={}-\frac{2\Big[w(w+x)+2x(u-x)\Big]}{uv(w+x)}+\frac{x}{uv(u-x)}\Big[\frac{uw-ux-2wx}{u}\ell_1 -(w+x)\ell_2 \Big].
\end{aligned}
\end{equation}
In the fourth ordering the common factor $1+1/N_c^2$ multiplies
\begin{equation}
\begin{aligned}
D_{4,+}^{[0]} &={}\frac{2\Big[(u-x)^3-uw^2-2wx(u-x)\Big]}{uwv(v-x)}\\
&\quad +\frac{1}{uwv}\Big[\frac{x(u-x)^2+w^2v}{v-x}\ell_0 +xv\ell_1 +(w+x)^2\ell_2 \Big],\\[6pt]
D_{4,-}^{[0]} &={}-\frac{2\Big[uv(v-x)+x^2(u-x)\Big]}{uwv(v-x)}+\frac{x}{uv}\Big[\frac{v+x}{v-x}\ell_0 +\ell_1 \Big].
\end{aligned}
\end{equation}

\paragraph*{Pure-singlet contribution.} Set $z=x/u$. The axial-vector projection has opposite signs in the two orderings. The longitudinal quark current couples only to $T_m$. For each input flavor the result is
\begin{equation}\label{ev-d-psaction}
\begin{aligned}
\mathcal S_m(x)={}&\int_x^1\frac{\dd u}{u^2}\Bigg\{
 \left(2C_F-\frac{C_A}{2}\right)\int_0^{1-u}\dd w\,
 \left[P_T^S T_{m,1}+P_\Delta^S\Delta_{m,1}\right]\\
 &+(C_A-2C_F)\bigg[\int_0^{1-u}\dd w\,
 \left[P_T^S T_{m,4}-P_\Delta^S\Delta_{m,4}\right]-4z(1-z)(1-2z)\int_{u-1}^1\dd w\,T_m(u-w,-u,w)\bigg]\Bigg\}.
\end{aligned}
\end{equation}
The two kernels are
\begin{equation}\label{ev-d-pst}
\begin{aligned}
 P_T^S={}&\frac{u+2w}{v}\,p_{qg}(z)(2-\ell_1+\ell_2)
 +\left[8z(1-z)+\frac{4xz}{w}\right]\ln\left(1+\frac{w(u-x)}{xv}\right),\\[4pt]
 P_\Delta^S={}&\frac{u}{v}\left[p_{qg}(z)(2-\ell_1+\ell_2)+8z(1-z)\right]
 -\frac{4xz}{w}\ln\left(1+\frac{w(u-x)}{xv}\right).
\end{aligned}
\end{equation}
All three integrals are ordinary improper integrals. The current term covers $u-1<w<1$. At the endpoint of the other two integrals,
\begin{equation}\label{ev-ps-limit}
 \lim_{w\to0^+}\frac{1}{w}\ln\left(1+\frac{w(u-x)}{xv}\right)=\frac{u-x}{xu}.
\end{equation}

\paragraph*{Three-gluon contribution.} Use the inputs in Eq.~\eqref{em-d-gginput}. For $u,w>0$ and $x<v<1$, set $t=x/v$. The contribution from the three-gluon matrix elements for a given $\eta=\pm$ reads,
\begin{equation}\label{ev-d-ggfull}
\begin{aligned}
 \mathcal G_\eta(x)={}&\int_0^1\dd w\int_0^{\min(w,1-w)}
 \frac{\dd u}{uwv}\,\mathbf1_{v>x}\Big\{
 (2C_F-C_A)\left[K_\eta(u,w)+K_\eta(w,u)\right]\\
 &\hspace{21mm}+\eta C_A\left[\mathbf1_{u>x}R_\eta(u,w)
 +\mathbf1_{w>x}R_\eta(w,u)\right]\Big\}.
\end{aligned}
\end{equation}
When $u$ and $w$ are interchanged, the inputs change as $(G,Y_{1},Y_{2},Y_{3})\mapsto-\eta(G,Y_1,Y_3,Y_2)$. This accounts for the exchange sign in the second ordering.

For $u<x<v$ the rational kernel is
\begin{equation}\label{ev-d-gglow}
\begin{aligned}
 K_\eta(u,w)={}&t(1-t)\left[1+(1+\eta)\frac wv(1-2t)\right](G+Y_1)\\
 &-\frac{1-t}{2}\left[G-2Y_3+\frac vw p_{qg}(t)(G-2Y_1)\right].
\end{aligned}
\end{equation}
For $x<u$ it becomes
\begin{equation}\label{ev-d-gghigh}
\begin{aligned}
 K_\eta(u,w)={}&\left[(1+\eta)\frac wv t(1-t)(1-2t)-t^2\right](G+Y_1)\\
 &+\frac{t-z}{2}(G-2Y_3)-\frac{z p_{qg}(t)+\eta(1-z)}2(G-2Y_1)\\
 &+\frac{x-\eta(u-x)}{2v}\,p_{qg}(z)(G-2Y_2)\\
 &+\left[z\big(z+\eta(1-z)\big)
 +(1+\eta)\left(1+\frac{2w}{u}\right)z(1-z)(1-2z)\right](G+Y_2).
\end{aligned}
\end{equation}
On this same trianglar integration region $x<u<1$ and $0<w<1-u$, the logarithmic kernel is
\begin{equation}\label{ev-d-ggadj}
\begin{aligned}
 R_\eta(u,w)={}&(G+Y_2)\Bigg\{
 \frac wu\left[1-\frac{2w}{v}z(1-z)\right]-\frac{w(u-x)}{v(x+w)}\\
 &\qquad-\left[\frac vu(1-2z)^2+\frac{2u}{v} z(1-z)\right]\ln\left(1+\frac{w(u-x)}{xv}\right)\\
 &\qquad+w\left[\frac{1-z}{x+w}+\frac{p_{qg}(z)}{u}-\frac{2z(1-z)}{v}\right]\ell_2\Bigg\}\\[4pt]
 &-\frac{G-2Y_3}{2}\Bigg\{4z(1-z)+\frac{2w}{v}-\frac{zw}{x+w}\\
 &\qquad-\left[1+\frac{w}{v}(1-2z)^2+\frac{4v}{w}z^2\right]\ln\left(1+\frac{w(u-x)}{xv}\right)\\
 &\qquad+w\left[\frac{1-z}{x+w}+\frac{(1-2z)^2}{v}\right]\ell_2\Bigg\}
 +\frac{3w(u-x)}{2v(x+w)}G .
\end{aligned}
\end{equation}
Add all pieces together in Eq.~\eqref{ev-d-ggfull} at the same integration point for a fixed $\eta$, with the support of each term as given. No additional plus distribution or diagonal term is needed at $u=0$. The endpoint limit for either ordering follows from Eq.~\eqref{ev-ps-limit},
\begin{equation}
 \lim_{w\to0^+}\frac{v}{w}\ln\left(1+\frac{w(u-x)}{xv}\right)=\frac{u-x}{x}.
\end{equation}

\subsection*{Poles}

We display the singular terms that remain after matching onto renormalized twist-$3$ operators but before soft subtraction and TMD ultraviolet renormalization. For $0<|x|<1$, we denote this intermediate coefficient by $\widetilde C_i$ and use the normalization of Eq.~\eqref{em-general},
\begin{equation}\label{pl-factors}
 \boldsymbol\Phi=Z_\Phi\otimes\boldsymbol\Phi^{\rm bare},\qquad
 \widetilde C_i=H_i\otimes Z_\Phi^{-1},\qquad
 C_i=U\widetilde C_i,\qquad U=\frac{Z_q}{Z_{\rm field}\sqrt{S}} .
\end{equation}
Here $H_i$ is the matching coefficient of the unsubtracted TMD operator onto the bare collinear twist-$3$ operator, expressed in $a_s=\alpha_s(\mu)/(4\pi)$. The factor $U$ contains the quark TMD counterterm $Z_q$, the inverse quark field renormalization $Z_{\rm field}^{-1}$ and the inverse square root of the soft factor $S$. We use the Ward identity to cancel the rapidity-finite longitudinal gluon self-energy terms in both $H_i$ and $S$.

With the modified $\delta$ regulator, rapidity divergences appear as logarithms of the damping parameter $\delta$. We keep the transverse scale factors unexpanded and write
\begin{equation}\label{pl-scales}
 \mathcal N_\epsilon=\left(\frac{\mu^2 b_T^2 e^{2\gamma_E}}{4}\right)^\epsilon
 e^{-\gamma_E\epsilon}\Gamma(1-\epsilon),\qquad
 L_\epsilon=\frac{\mathcal N_\epsilon-1}{\epsilon},\qquad
 l_\delta=\ln\frac{\delta}{|x|p^+},\qquad q_\delta=C_F(3+4l_\delta).
\end{equation}
The soft factor is evaluated at $\Delta=\zeta\,e^{2l_\delta}$. The logarithm $l_\delta$ depends on the measured fraction $x$ entering the Sivers function. We write $\stackrel{\rm sing}{=}$ when both sides have the same poles in $\epsilon$ and the same coefficients of $l_\delta$ and $l_\delta^2$ through order $\epsilon^0$.

\paragraph*{Singular terms after collinear subtraction.}
Define $V_i(\epsilon)$ by the two nonzero kernels $V_{qq}=(2C_F-C_A)(1-z)$ and $V_{qG}=3z(1-z)/(2-\epsilon)$ with the measures in Eq.~\eqref{em-p-match}. At $\epsilon=0$ these are the terms in Eq.~\eqref{em-p-one} away from $z=1$. Using the evolution kernels of Eq.~\eqref{ev-general}, we obtain
\begin{equation}\label{pl-rows}
\begin{aligned}
 \widetilde C_i^{(1)}&=\mathcal A_1 C_i^{(0)}+\mathcal N_\epsilon V_i(\epsilon)-L_\epsilon P_i^{(0)},\\
 \widetilde C_i^{(2)}&\stackrel{\rm sing}{=}\mathcal A_2 C_i^{(0)}
 +\mathcal A_1\big[\mathcal N_\epsilon V_i(\epsilon)-L_\epsilon P_i^{(0)}\big].
\end{aligned}
\end{equation}
The factors multiplying the tree-level matching coefficient are
\begin{equation}\label{pl-local}
\begin{aligned}
 \mathcal A_1={}&\frac{\mathcal N_\epsilon q_\delta}{\epsilon},\qquad
 \beta_0=\frac{11C_A-2n_f}{3},\\
 \mathcal A_2={}&\frac{\mathcal A_1^2}{2}-\frac{\beta_0}{\epsilon}\mathcal A_1
 +\mathcal N_\epsilon^2\frac{\beta_0 q_\delta/2+C_F C_A(\zeta_2+2\ln2)}{\epsilon^2}\\
 &+\mathcal N_\epsilon^2\left\{\frac{c_\delta}{\epsilon}
 +2C_F l_\delta\left[C_A\left(\frac{404}{27}-14\zeta_3\right)-\frac{56}{27}n_f\right]\right\},\\
 c_\delta={}&C_F^2\left(\frac34-6\zeta_2+12\zeta_3\right)
 +C_F C_A\left[\frac{17}{12}+\frac{22}{3}\zeta_2-\frac{21}{2}\zeta_3+4\ln2
 +\left(\frac{134}{9}-4\zeta_2\right)l_\delta\right]\\
 &-C_F n_f\left(\frac{1+8\zeta_2}{6}+\frac{20}{9}l_\delta\right).
\end{aligned}
\end{equation}
The term $-\beta_0\mathcal A_1/\epsilon$ comes from coupling renormalization and carries only one power of $\mathcal N_\epsilon$. The $1/\epsilon^4$ and $1/\epsilon^3$ poles cancel. The only quadratic rapidity logarithm is $8C_F^2\mathcal N_\epsilon^2 l_\delta^2/\epsilon^2$ in $\mathcal A_1^2/2$.

\paragraph*{Soft-gluon pole.}
On $u=0$ the only singular one-loop kernel is $\mathcal A_1\delta(1-z)$ in the $qq$ channel. With the measures and the negative-$x$ prescription of Eq.~\eqref{em-p-match}, the nonvanishing singular parts of the two-loop matching
coefficients are
\begin{equation}\label{pl-diagonal}
\begin{aligned}
 \widetilde C_{qq}^{(2)}(z)&\stackrel{\rm sing}{=}
 \big[\mathcal A_2-(3C_F-2C_A)\mathcal A_1 L_\epsilon\big]\delta(1-z)
 +(2C_F-C_A)\mathcal A_1\left[\mathcal N_\epsilon(1-z)-L_\epsilon\frac{1+z^2}{(1-z)_+}\right],\\
 \widetilde C_{qG}^{(2)}(z)&\stackrel{\rm sing}{=}
 \mathcal A_1\left[\frac{3\mathcal N_\epsilon}{2-\epsilon}z(1-z)-\frac{L_\epsilon}{2}p_{qg}(z)\right],\qquad
 \widetilde C_{qY}^{(2)}(z)\stackrel{\rm sing}{=}-\frac{\mathcal A_1 L_\epsilon}{2}p_{qg}(z),
\end{aligned}
\end{equation}
where $p_{qg}(z)=z^2+(1-z)^2$. 

\paragraph*{Off-diagonal non-singlet lines.}
In the $(T_i+\Delta T_i,T_i-\Delta T_i)$ basis of Eq.~\eqref{em-l-match}, the two branches give
\begin{equation}\label{pl-lines}
 \boldsymbol{\widetilde C}_{q,w}^{(2)}(z)\stackrel{\rm sing}{=}
 -\frac{C_A\mathcal A_1 L_\epsilon}{(1-z)_+}\begin{pmatrix}1\\ z\end{pmatrix},\qquad
 \boldsymbol{\widetilde C}_{q,u}^{(2)}(z)\stackrel{\rm sing}{=}
 -(2C_F-C_A)\mathcal A_1 L_\epsilon\begin{pmatrix}z-1\\ z\end{pmatrix}.
\end{equation}

\paragraph*{Two-dimensional distributions.}
Let $\mathcal P^{(0)}$ be the one-loop evolution kernel in the full twist-$3$ basis, which is related to the Qiu-Sterman kernel by $P_i^{(0)}=C_i^{(0)}\otimes\mathcal P^{(0)}$. The apparent poles multiplying the iterated one-loop kernels and the two-loop evolution kernel combine into
\begin{equation}\label{pl-iterated}
 \frac{(\mathcal N_\epsilon-1)^2}{2\epsilon^2}\,P_i^{(0)}\otimes\mathcal P^{(0)}
 -\frac{\mathcal N_\epsilon(\mathcal N_\epsilon-1)}{\epsilon}\,V_i(0)\otimes\mathcal P^{(0)}
 +\frac{1-\mathcal N_\epsilon^2}{2\epsilon}\,P_i^{(1)} .
\end{equation}
Using Eq.~\eqref{pl-scales}, all three prefactors are regular at $\epsilon=0$ and independent of $l_\delta$. Hence neither the two-dimensional kernels nor the pure-singlet channel contributes to the singular part of $\widetilde C_i^{(2)}$.

\paragraph*{Cancellation of poles.}
If the soft and TMD factors are applied first, the poles left before the last collinear subtraction are
\begin{equation}\label{pl-collinear}
 \left[(UH_i)^{(2)}-C_i^{(1)}\otimes Z_\Phi^{(1)}\right]_{\rm poles}
 =\frac{P_i^{(0)}\otimes\mathcal P^{(0)}+\beta_0 P_i^{(0)}}{2\epsilon^2}
 -\frac{P_i^{(1)}}{2\epsilon}
 =C_i^{(0)}\otimes Z_\Phi^{(2)} .
\end{equation}
Here $Z_\Phi^{(1)}=-\mathcal P^{(0)}/\epsilon$ is the one-loop counterterm for the twist-$3$ operators $\bm\Phi$. The two one-loop kernels must be convolved before the soft-gluon-pole projection. Neither residue depends on the scales or on $l_\delta$.

In the order used in Eq.~\eqref{pl-rows}, write $U=1+a_sU_1+a_s^2U_2+\cdots$. The combination $U_1+\mathcal A_1$ is finite and independent of $l_\delta$. At two loops, $U_2-U_1^2/2\stackrel{\rm sing}{=}\mathcal A_1^2/2-\mathcal A_2$. Combining the three contributions gives
\begin{equation}\label{pl-cancel}
 C_i^{(2)}=\widetilde C_i^{(2)}+U_1\widetilde C_i^{(1)}+U_2 C_i^{(0)}
 \stackrel{\rm sing}{=}0 .
\end{equation}
Thus neither dimensional poles nor regulator logarithms survive in the renormalized matching coefficient. The cancellation keeps the rapidity scale $\zeta$ dependence.

\subsection*{Logarithmic Terms}

For $0<|x|<1$, we use
\begin{equation}\label{lt-scales}
 L_b=\ln\frac{\mu^2 b_T^2 e^{2\gamma_E}}{4}=\ln\frac{\mu^2}{\mu_b^2},
 \qquad l_\zeta=\ln\frac{\mu^2}{\zeta}.
\end{equation}

Recall that the tree-level matching coefficient $C_i^{(0)}$ in Eq.~\eqref{em-general} projects onto the QS function, $C_i^{(0)}\otimes\boldsymbol\Phi=T_i(-x,0,x)$, as shown in Eq.~\eqref{em-p-match}.
The one-loop QS evolution kernel $P_i^{(0)}=C_i^{(0)}\otimes\mathcal P^{(0)}$ in Eq.~\eqref{ev-general} includes both the diagonal terms in Eqs.~\eqref{ev-p-evol}--\eqref{ev-p-lo} and the off-diagonal lines in Eqs.~\eqref{ev-l-evol}--\eqref{ev-l-lo}.

\paragraph*{Logarithms from the pole terms.}
The $L_b$-dependent terms of order $\epsilon^0 l_\delta^0$ on the right-hand side of Eq.~\eqref{pl-rows} are
\begin{equation}\label{lt-rows}
\begin{aligned}
 B_i^{(1)}={}&L_b\big[3C_F C_i^{(0)}-P_i^{(0)}\big],\\
 B_i^{(2)}={}&\left\{2c_0 L_b+C_F L_b^2\left[9C_F+\frac32\beta_0+2C_A(\zeta_2+2\ln2)\right]\right\}C_i^{(0)}
 +6C_F L_b V_i(0)-\frac92 C_F L_b^2 P_i^{(0)},
\end{aligned}
\end{equation}
where $c_0$ denotes the $l_\delta$-independent part of $c_\delta$ in Eq.~\eqref{pl-local}. The finite logarithms from Eq.~\eqref{pl-iterated} are
\begin{equation}\label{lt-iterated}
 \frac{L_b^2}{2}\,P_i^{(0)}\otimes\mathcal P^{(0)}
 -L_b\big[V_i(0)\otimes\mathcal P^{(0)}+P_i^{(1)}\big].
\end{equation}

In addition to $B_i^{(2)}$ and the terms in Eq.~\eqref{lt-iterated}, the remaining $\beta_0$-dependent logarithms in $\widetilde C_i^{(2)}$ are
\begin{equation}\label{lt-coupling}
 \beta_0 L_b V_i(0)-\frac{\beta_0}{2}L_b^2 P_i^{(0)} .
\end{equation}

\paragraph*{Renormalized matching coefficients.}
For general $\mu$ and $\zeta$, the logarithmic contributions relative to the natural scales in Eq.~\eqref{em-scales} are
\begin{equation}\label{lt-matching}
\begin{aligned}
 C_{i,\mathrm{log}}^{(1)}={}&h_1 C_i^{(0)}-L_b P_i^{(0)},\\
 C_{i,\mathrm{log}}^{(2)}={}&h_2 C_i^{(0)}+(h_1+\beta_0 L_b)R_i
 -L_b\left(h_1+\frac{\beta_0 L_b}{2}\right)P_i^{(0)}\\
 &+\frac{L_b^2}{2}\,P_i^{(0)}\otimes\mathcal P^{(0)}
 -L_b\big[R_i\otimes\mathcal P^{(0)}+P_i^{(1)}\big],
\end{aligned}
\end{equation}
with the coefficient expanded as $C_{i,\mathrm{log}} = \sum_n a_s^n C_{i,\mathrm{log}}^{(n)}$ and $R_i=V_i(0)-C_F\zeta_2 C_i^{(0)}$ is the one-loop coefficient in Eq.~\eqref{em-p-one}, with $V_i(\epsilon)$
defined above Eq.~\eqref{pl-rows}. The scalar coefficients are
\begin{equation}\label{lt-scalar}
\begin{aligned}
 h_1={}&C_F L_b(3+2l_\zeta-L_b),\\
 h_2={}&\frac{h_1^2}{2}
 +C_F\beta_0 L_b^2\left(\frac32+l_\zeta-\frac23 L_b\right)
 +C_F L_b(2l_\zeta-L_b)\left[C_A\left(\frac{67}{9}-2\zeta_2\right)-\frac{10}{9}n_f\right]\\
 &+C_F(l_\zeta-L_b)\left[C_A\left(\frac{404}{27}-14\zeta_3\right)-\frac{56}{27}n_f\right]\\
 &+C_F L_b\left[C_F\left(\frac32-12\zeta_2+24\zeta_3\right)
 +C_A\left(\frac{961}{54}+11\zeta_2-26\zeta_3\right)
 -n_f\left(\frac{65}{27}+2\zeta_2\right)\right].
\end{aligned}
\end{equation}

Known evolution and NLO matching~\cite{Echevarria:2016scs,Braun:2009mi,Scimemi:2019gge,Rein:2022odl} predict all logarithmic terms except $-L_b P_i^{(1)}$ in Eq.~\eqref{lt-matching}, which involves our new two-loop twist-$3$ evolution kernel. 
\end{widetext}
\end{document}